\documentclass[10.5pt,compsoc]{tst}
\usepackage{graphicx}
\usepackage{footmisc}
\usepackage{subfigure}
\usepackage{url}
\usepackage{multirow}
\usepackage[noadjust]{cite}
\usepackage{amsmath,amsthm}
\usepackage{amssymb,amsfonts}
\usepackage{booktabs}
\usepackage{color}
\usepackage{ccaption}
\usepackage{booktabs}
\usepackage{float}
\usepackage{fancyhdr}
\usepackage{caption}
\usepackage{xcolor,stfloats}
\usepackage{comment}
\graphicspath{{figures/}}
\usepackage{cuted}  
\usepackage{captionhack}
\usepackage{epstopdf}
\usepackage{amsmath}
\usepackage{amssymb}

\usepackage{graphicx}
\usepackage{textcomp}
\usepackage{xcolor}
\usepackage{ifpdf}
\usepackage[linesnumbered,ruled,vlined]{algorithm2e}
\newcommand{\STATE}{\relax}

\headevenname{\normalsize{\textbf{\emph{Tsinghua Science and Technology, xxxxx}} 20xx, xx(x): xxx--xxx}}%
\headoddname{}%

\newtheoremstyle{mystyle}{0pt}{0pt}{\normalfont}{1em}{\bf}{}{1em}{}
\theoremstyle{mystyle}

\newcommand{\upcite}[1]{\textsuperscript{\cite{#1}}}

\newcommand{\nop}[1]{}

\makeatletter
\renewcommand{\@biblabel}[1]{[#1]\hfill}
\makeatother

\begin{document}

\thispagestyle{empty}

\clearpage

\hyphenpenalty=50000

\makeatletter
\newcommand\mysmall{\@setfontsize\mysmall{7}{9.5}}

\newenvironment{tablehere}
  {\def\@captype{table}}
  {}
\newenvironment{figurehere}
  {\def\@captype{figure}}
  {}

\thispagestyle{plain}%
\thispagestyle{empty}%

\let\temp\footnote
\renewcommand \footnote[1]{\temp{\normalsize #1}}
{}
\vspace*{-40pt}
\noindent{\normalsize\textbf{\scalebox{0.885}[1.0]{\makebox[5.9cm][s]
{TSINGHUA\, SCIENCE\, AND\, TECHNOLOGY}}}}

\vskip .2mm
{\normalsize
\textbf{
\hspace{-5mm}
\scalebox{1}[1.0]{\makebox[5.6cm][s]{%
I\hfill S\hfill S\hfill N\hfill{\color{white}%
l\hfill l\hfill}1\hfill0\hfill0\hfill7\hfill-\hfill0\hfill2\hfill1\hfill4
\hfill \color{white}{\quad 0\hfill ?\hfill /\hfill ?\hfill ?\quad p\hfill p\hfill  ?\hfill ?\hfill ?\hfill --\hfill ?\hfill ?\hfill ?}\hfill}}}}

\vskip .2mm
{\normalsize
\textbf{
\hspace{-5mm}
\scalebox{1}[1.0]{\makebox[5.6cm][s]{%
DOI:10.26599/TST.2024.9010087}}}}

\vskip .2mm\noindent
{\normalsize\textbf{\scalebox{1}[1.0]{\makebox[5.6cm][s]{%
\color{black}{V\hfill o\hfill l\hfill u\hfill m\hfill%
e\hspace{0.356em}xx,\hspace{0.356em}N\hfill u\hfill%
m\hfill b\hfill e\hfill r\hspace{0.356em}x,\hspace{0.356em}%
x\hfill x\hfill x\hfill x\hfill x\hfill%
x\hfill x\hfill \hspace{0.356em}2\hfill0\hfill x\hfill x}}}}}\\

\begin{strip}
{\center
{\LARGE\textbf{
 Throughput Optimization for Multi-UAV-Assisted Offshore Internet of Things: A Hypergraph Approach}}
\vskip 9mm}

{\center {\sf \large
Shuang Qi, Bin Lin*, Xu Hu, Chaoyue Zhang, Luyao Zheng, Liping Qian, Yuan Wu
}
\vskip 5mm}

\centering{
\begin{tabular}{p{160mm}}

{\normalsize
\linespread{1.6667} %
\noindent
\bf{Abstract:} {\sf
The rapid growth of marine applications lead to a significant increase in Maritime Devices (MDs). Traditional shore-based maritime communication networks face limitations such as overloaded and transmission distance to provide network services for MDs. Unmanned Aerial Vehicles (UAVs) act as relays that can expand coverage and enhance service quality for offshore communication networks. We consider a Multi-UAV-assisted Offshore Internet of Things (mUAV-OIoT), and formulate a throughput maximization problem by jointly optimizing channel allocation, Leader MD (LMD) selection, UAV-LMD association and LMD-MD association. We propose the Hypergraph-based Two-Stage Matching (HTSM) algorithm where a Hypergraph-based LMD Selection (HLMDS) strategy is employed firstly to identify the set of LMDs. Secondly, the Kuhn-Munkres algorithm is used to optimize the UAV-LMD association and a Weighted Three-dimensional Hypergraph Matching (WTHM) algorithm is designed to solve the LMD-MD association and channel allocation. Numerical results show that the HTSM algorithm outperforms benchmark algorithms regarding throughput.
}
}

\end{tabular}
}
\vskip 6mm

\vskip -3mm
\small\end{strip}

\thispagestyle{plain}%
\thispagestyle{empty}%
\makeatother
\pagestyle{tstheadings}

\begin{figure}[b]
\vskip -6mm
\begin{tabular}{p{44mm}}
\toprule\\
\end{tabular}
\vskip -4.5mm
\noindent
\setlength{\tabcolsep}{1pt}
\begin{tabular}{p{1.5mm}p{79.5mm}}

$\bullet$& Shuang Qi, Bin Lin, Xu Hu, Chaoyue Zhang and Luyao Zheng are with the Information Science and Technology College, Dalian Maritime University, Dalian 116026, China. E-mail: qishuang\_0315@163.com; binlin@dlmu.edu.cn; huxu@dlmu.edu.cn; zcy\_11335577@163.com; 2639442776@qq.com.\\ 
$\bullet$& Liping Qian is with the College of Information Engineering, Zhejiang University of Technology, Hangzhou 310014, China. E-mail: lpqian@zjut.edu.cn. \\
$\bullet$& Yuan Wu is with the State Key Laboratory of Internet of Things for Smart City, University of Macau, Macau, China E-mail: yuanwu@um.edu.mo). \\
$\sf{*}$&
To whom correspondence should be addressed. \\
          &          Manuscript received: 2023-09-27;
          revised: 2024-05-08;
          accepted: 2024-05-09

\end{tabular}
\end{figure}\large

\large

\vspace{3.5mm}

\section{Introduction}

The booming marine transportation and marine fishery, have witnessed in a surge in the variety and quantity of Maritime Devices (MDs). A new paradigm for the Internet of Things (IoT) is created by this fact, i.e., Maritime Internet of Things (MIoT). MIoT is capable of connecting various MDs (e.g., ships and buoys) to support various types of maritime services by establishing communication between MDs and coastal stations as well as among MDs\upcite{b1}. For instance, it is possible to achieve remote control of unmanned systems, increase the efficiency of marine rescue\upcite{b2} and expand the monitoring range of the marine environment\upcite{b3,b4}. 

Currently, several commercially mature and ready technologies, such Long Term Evolution (LTE) and Narrow Band Internet of Things (NBIoT), can be used in shore-based maritime communication networks to offer cost-effective options for offshore applications (10 km)\upcite{b5}. However, the demand for communication grows significantly as a result of the growing number of MDs in offshore areas, placing an overwhelming burden on traditional shore-based communication networks. Additionally, due to the limited communication resource, it is crucial to ensure that it is essential to make sure that they are utilized as fully as possible through effective planning and management. 

To address above challenge, employing Unmanned Aerial Vehicles (UAVs) as relay communication nodes to aid in signal transmissions among Base Stations (BSs) and MDs is envisioned as promising solutions, thereby improving the coverage range and enhancing the service capabilities of the traditional shore-based maritime communication networks\upcite{b6}. Meanwhile, some communication resource allocation schemes (e.g., bandwidth allocation\upcite{b7}, power allocation\upcite{b8,b9} and time slot allocation, etc.) are studied in UAV-assisted communication networks. Sun et al.\upcite{b7} investigated the UAV-assisted IoT networks and proposed an Age of Information (AoI)-energy-aware data collection scheme. The UAV flight speed, UAV location, and bandwidth are the variables used to minimize the predicted average AoI. Multiple mobile users are taken into account in some scenarios. Zhen et al.\upcite{b8} optimized the Three-Dimensional (3D) location of the UAV and transmit power, aiming to improve the sum rate. Similar to this, Yi et al.\upcite{b9} optimized the 3D position and transmit power of the UAV, with the goal of enhancing the minimum capacity.

The aforementioned studies mainly focus on UAV-assisted land communication networks. Since BSs cannot be deployed on the sea surface, the UAV-assisted MIoT shows potential advantages due to the flexibility and maneuverability. At present, most research in this field concentrated on the scenario of marine data collection, with the data receiving terminal being the BS. To extend the network lifetime, Ma et al.\upcite{b10} developed a UAV-assisted network for remote marine data collection. They jointly optimized resource allocation and UAV deployment to achieve this. Liu et al.\upcite{b11} introduced a novel scheme to enhance the energy efficiency of ocean monitoring networks assisted by UAVs. The proposed scheme focused on optimizing the transmit power of buoys and sensors, scheduling data transmissions, and designing optimal UAV trajectories, aiming to maximize the overall energy efficiency of the network while ensuring a minimum throughput threshold is met.

However, UAVs also need to deliver data for MDs such as smart ships. Zhang et al.\upcite{b12} proposed a single UAV deployment problem to maximize the average achievable rate, considering the channel environment in the marine network, and demonstrated the difference in performance between the air-to-ground model and the air-to-sea model. Guan et al.\upcite{b13} considered a single UAV-assisted maritime communication relay system, taking into account both uplink and downlink services, and proposed a minimum-maximum optimization problem for link capacity by optimizing UAV deployment and communication resource allocation.

Since the increasing traffic demands from various MDs cause a large amount of energy consumption, thus limiting the communication capabilities of UAVs with the battery constraint. Adopting multiple UAVs is an effective way to improve maritime communication quality. Considering the sparse distribution of IoT devices in the ocean, Fang et al.\upcite{b14} proposed a hybrid satellite-UAV-terrestrial network based on Non-Orthogonal Multiple Access (NOMA). In this study, a joint power allocation problem was formulated to maximize the sum rate of the network while taking into account the interference between different groups. Lyu et al.\upcite{b4} deployed multiple Unmanned Surface Vehicles (USVs) to cooperatively monitor the maritime environment and studied a UAV-USV cooperative transmission strategy to improve the network total throughput under constraints of interruption probability, transmission power, and available channels.

The hypergraph is a powerful mathematical tool that can describe complex relationships among nodes. In traditional graph models, edges can only represent direct connections between two nodes, while hypergraph models allow edges to connect multiple nodes that can express high-order relationships among nodes. In wireless networks, hypergraph is primarily used in two different scenarios.

On the one hand, hypergraphs can not only describe the interference relationship between two terminals, but also the cumulative interference among multiple terminals. Zhang et al. \upcite{b15} used hypergraph coloring to simulate the cumulative interference from multiple D2D pairs, thus eliminating interference between devices. Shao et al.\upcite{b16} constructed a directed hypergraph to model the complex interference relationship of dense cloud NOMA small cell networks, while capturing the cumulative interference effect and asymmetric interference of the network, and achieved the maximization of user service quality through optimizing channel allocation and user pairing.

On the other hand, hypergraph models can solve the resource allocation problem in the communication network. Wang et al.\upcite{b17} created a weighted 3D interference hypergraph to simulate the complex interference environment of NOMA-based vehicular networks, and with the help of this hypergraph, further proposed a 3D matching resource allocation protocol based on interference hypergraph, which includes both greedy 3D matching algorithm and iterative 3D matching algorithm. Chai et al.\upcite{b18} proposed a hypergraph-based 3D matching algorithm for device-to-device assisted massive machine-type communication networks, which jointly optimized relay selection and channel allocation. Simulation results showed that the proposed algorithm has lower computational complexity and achieved higher energy efficiency. Although the hypergraph models have been widely applied in terrestrial networks, its application in maritime wireless communication networks is relatively limited. There is a lack of hypergraph modeling methods and optimization algorithms specifically tailored for the maritime environment. Further investigation is needed to explore the applicability and effectiveness of hypergraph models in maritime wireless communication networks.

Based on the aforementioned observations, in this paper, we utilize multiple UAVs as relays to transmit data packets from the shore BS to the MDs, aiming to reduce the overloaded pressure in the traditional shore-based maritime communication network. To further enhance the network performance, we build a hypergraph for MDs to obtain the Leader MDs (LMDs), which serve as relays to receive signals from the UAV and send them to other MDs. Considering the Signal-to-Interference and Noise Ratio (SINR) requirement, an optimization problem is formulated to maximize the network total throughput, and the corresponding solution is developed. The following is a summary of our contributions specifically.
\begin{itemize}
\item We consider a Multi-UAV-assisted Offshore Internet of Things (mUAV-OIoT), and bulid a hypergraph for MDs to obtain the set of LMDs. Then, we propose a throughput maximization problem by jointly optimizing the channel allocation, LMD selection, the UAV-LMD association, and the LMD-MD association.
\item A Hypergraph-based Two-Stage Matching (HTSM) algorithm is developed. Specifically, in the first phase, we design a Hypergraph-based Leader MD Selection (HLMDS) strategy to optimize the set of LMDs, thereby decomposing the original problem into two independent sub-problems, i.e., the throughput maximization between the UAV and the LMD and the throughput maximization between the LMD and the MD. 
\item For the throughput maximization between the LMD and the MD sub-problem, we propose a Weighted Three-dimensional Hypergraph Matching (WTHM) algorithm to optimize the association between the LMD and the MD, and the channel allocation.
\end{itemize}

The remainder of the paper is structured as shown below. Section 2 provides a description of the system model. Section 3 presents the problem formulation. Section 4 proposes an HLMDS strategy and an HTSM algorithm. Simulation results are provided in Section 5, followed by the conclusion in Section 6.  
\begin{figure}[t]
\centering
\includegraphics[width=80mm]{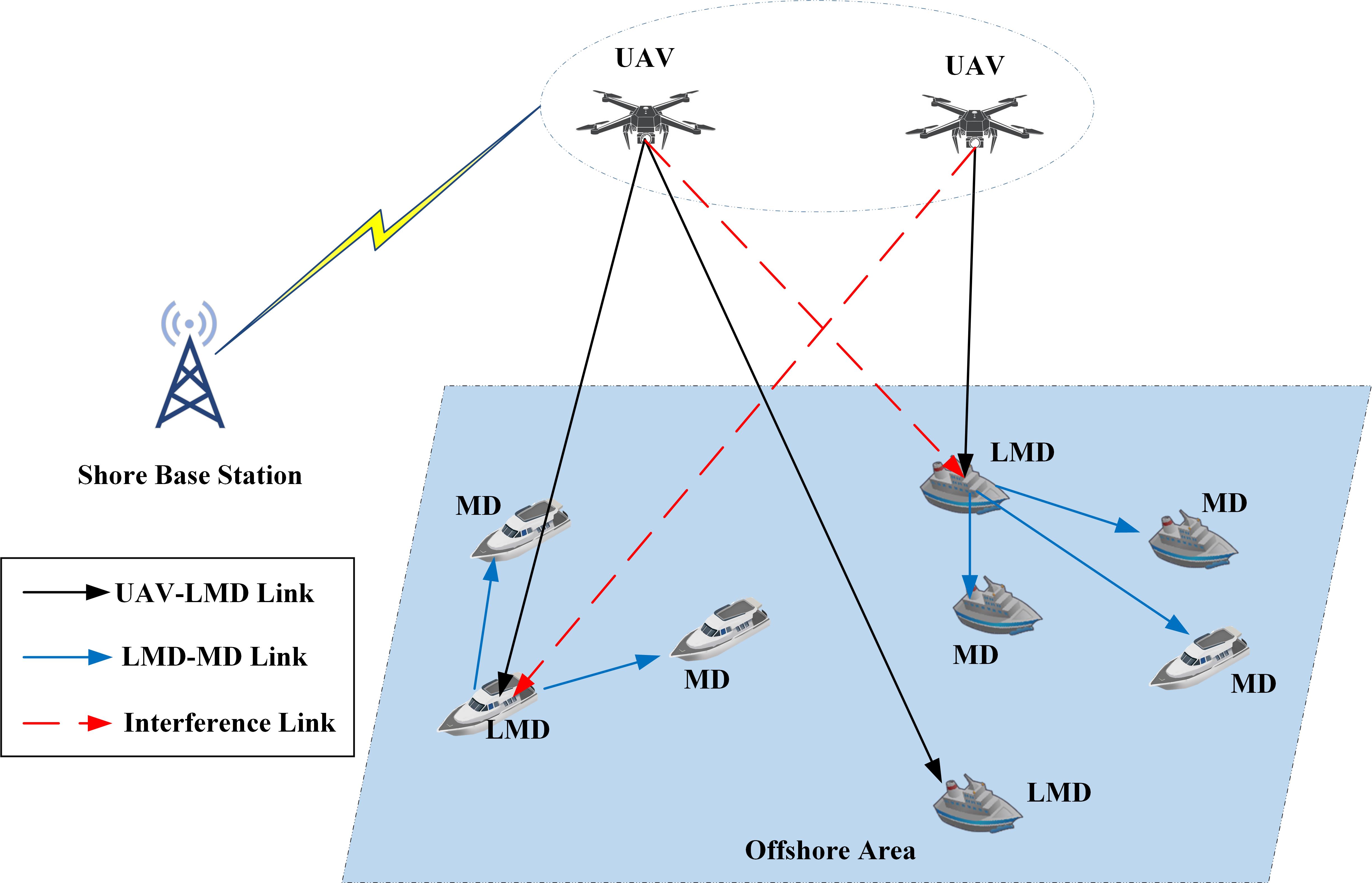}
\caption{The mUAV-OIoT network model}
\label{fig.1}
\end{figure}
\section{System Model}
\subsection{Network Model}
We consider an mUAV-OIoT that consists of a shore BS, $U$ UAVs, and $M$ MDs on the sea surface, as shown in Fig. \ref{fig.1}. In the mUAV-OIoT, the shore BS is deployed on land to provide continuous network service including weather forecasts and navigational-aided information for various vessels to enhance operational efficiency and ensure safety at sea. UAVs play roles as relay nodes to forward data packets from the shore BS to the MDs. To reduce the communication pressure of the UAVs, we select some MDs as the relay for the next hop, marked as LMD. The set of UAVs is denoted as $\mathcal{U}=\{1, 2, ...,u,...,U\}$. The sets of LMDs and MDs are $\mathcal{L}=\{1, 2, ...,l,...,L\}$ and $\mathcal{M}=\{1, 2, ...,m,...,M\}$, respectively. We consider there is only one data link operating at Medium Frequency (MF) to assist data packets send from the shore BS to UAVs. Moreover, due to the high transmit power and reliable communication mechanism employed by the shore BS, we assume that data packets can be successfully received by the UAVs without any collisions. Thus, we focus on the data transmission between the UAV and the MD.\\
Let $\mathbf{q}_{u}={(x_{u},y_{u},z_{u})}$ denotes the 3D coordinate of UAV $u$ in the 3D cartesian coordinate system, where $z_{u}$ denotes the altitude height of UAV $u$ above the sea surface and the Z-axis coordinate of the sea surface is zero. The 3D coordinate of LMD $l$ and MD $m$ are $\mathbf{q}_{l}={(x_{l},y_{l},0)}$ and $\mathbf{q}_{m}={(x_{m},y_{m},0)}$, respectively. Then, we can obtain the Euclidean distance from UAV $u$ to LMD $l$ that can be expressed as
\begin{equation}
d_{u,l}={\Vert \mathbf{q}_{u}-\mathbf{q}_{l} \Vert}=\sqrt{(x_u-x_l)^2+(y_u-y_l)^2+z_u^2},
\end{equation}
and the distance between LMD $l$ and MD $m$ is  
\begin{equation}
d_{l,m}={\Vert \mathbf{q}_{l}-\mathbf{q}_{m} \Vert}=\sqrt{(x_l-x_m)^2+(y_l-y_m)^2}.
\end{equation}

We assume that the positions of UAVs and MDs remain unchanged for signal transmissions.

\subsection{Hypergraph Model}
To characterize whether communication links can be established among MDs and select suitable LMDs, we establish a hypergraph model on MDs based on the concept of hypergraph, which is denoted as $\mathcal{H}=(\mathcal{M}^{\text{ini}}, \mathcal{E})$. The specific definition is explained as follows. At the beginning of each time slot, the number of LMDs is zero, i.e., $|\mathcal{L}|=0$. And the set of MDs is $\mathcal{M}^{\text{ini}}=\{1, 2, ...,m^{\text{ini}},...,M^{\text{ini}}\}$. 
\begin{figure}[t]
\centering 
{\includegraphics[width=80mm]{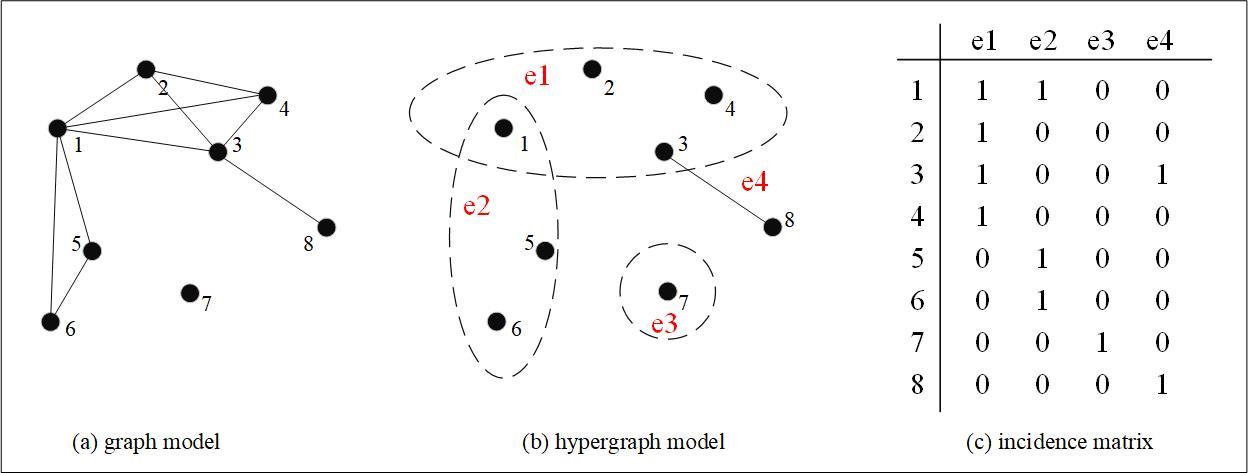}}
\caption{The hypergraph model and the corresponding incidence matrix.}
\label{fig.2}
\end{figure}

\textbf{Hypergraph}: Let $\mathcal{M}^{\text{ini}}=\{1, 2, ...,m^{\text{ini}},...,M^{\text{ini}}\}$ be a finite set, a hypergraph $\mathcal{H}$ on $\mathcal{M}^{\text{ini}}$ is a family $\mathcal{E}=\{e_1, e_2,..., e_{\Pi}\}$ of subsets of $\mathcal{M}^{\text{ini}}$\upcite{b20}, such that
\begin{equation}
\bigcup\limits_{i=1}^{\Pi}e_i=\mathcal{M}^{\text{ini}},
\end{equation}
where the element $m^{\text{ini}}$ in $\mathcal{M}^{\text{ini}}$ is the vertex of hypergraph $\mathcal{H}$. $e_1, e_2,..., e_{\Pi}$ are the hyperedges of hypergraph $\mathcal{H}$, and $\Pi$ is the number of hyperedges.

An arbitrary hyperedge is a set of multiple MDs, i.e., $e_i=\{m_{1}^{\text{ini}}, m_{2}^{\text{ini}},...,m_{M_i}^{\text{ini}}\} \subset \mathcal{M}^{\text{ini}}$. In other words, each hyperedge is a subset of the $\mathcal{M}^{\text{ini}}$, where all nodes within this subset have communication links among themselves. Consequently, we select the intersection of any two hyperedges as the set of LMDs, ensuring a complete linkage between the LMD and the MD. The detailed explanation of the LMD selection strategy is illustrated in Sec. 4.

An incidence matrix is given to specifically illustrate the definition of hypergraph, as shown in Fig. \ref{fig.2}. In the incidence matrix, every vertex corresponds to one row and every hyperedge corresponds to one column, respectively. If vertex $j$ is incident to hyperedge $e_i$, the $(j, i)$-entry in the matrix is set to 1, otherwise the entry it is 0. For instance, since the hyperedge comprises vertices 1,5 and 6, accordingly, the elements in the first, fifth and sixth rows of the second column in the incidence matrix are set to 1, and the other rows in this column are set to 0. The key notations utilized are summarized in Table ~\ref{table 1}.

\begin{table}[t]
\renewcommand{\arraystretch}{1.3}
\caption{KEY NOTATIONS}
\label{table 1}
\centering
\begin{tabular}{c p{6cm}}
\\
\hline
\textbf{Notations} & \textbf{Descriptions}\\
\hline
$\mathcal{M}^{\text{ini}}$ & The set of MDs at the beginning of each time slot\\
$\mathcal{U}$ & The set of UAVs\\
$\mathcal{M}$ & The set of MDs\\
$\mathcal{L}$ & The set of LMDs\\
$G_{u,l}$ & The channel power gain from UAV $u$ to LMD $l$\\
$G_{l,m}^{k}$ & The channel power gain from LMD $l$ to MD $m$\\
$B_u$ & The bandwidth of UAV $u$ used to serve LMDs\\
$B_k$ & The bandwidth of each LMD used to serve MDs\\
$p_{u,l}$ & The transmit power of UAV $u$\\
$p_{l,m}^{k}$ & The transmit power of LMD $l$\\
$\sigma^2$ & Additive noise power\\
$\alpha_{u,l}$ & The association indicator between UAV $u$ and LMD $l$\\
$\beta_{l,m}$ & The association indicator between LMD $l$ and MD $m$\\
$\theta_{l,k}$ & The association indicator between channel $k$ to LMD $l$\\
$\gamma_{\text{min}}$ & The predefined SINR threshold\\
$\gamma_{l,m}^{k}$ & The SINR of LMD $l$ to MD $m$\\
\hline
\end{tabular}
\end{table}

\subsection{Channel Model}
In the downlink mUAV-OIoT, data packets transmissions from UAVs to MDs through two links, i.e., the UAV-LMD link and the LMD-MD link, respectively. In the UAV-LMD link, UAVs transmit data packets to LMDs. Since multiple UAVs share the same channel, co-channel interference is generated among LMDs. Subsequently, in the LMD-MD link, LMDs employ the amplify-and-forward strategy to relay data packets to other MDs. When multiple LMDs are allocated to the same channel, co-channel interference is generated among MDs. 

\paragraph{UAV-LMD link:} It is acceptable to presume that the UAV and the LMD have reliable LoS communication channels. Consequently, since the channel power gain is determined by the distance between UAV $u$ and LMD $l$, which follows a free space path loss model\upcite{b21}. Thus,it can be expressed as
\begin{equation}
G_{u,l}=\rho_{0}d_{u,l}^{-2}=\frac{\rho_{0}}{{\Vert \mathbf{q}_{u}-\mathbf{q}_{l} \Vert}^2},
\end{equation}
where $\rho_{0}$ is the channel power gain at the reference distance of $d_{0}=1$m. In the actual scenario, the number of LMDs is always greater than the number of UAVs, i.e., $L\geq U$, due to the energy limitation and its costs. To represent whether UAV $u$ can transmit data packets to LMD $l$, we employ a binary variable $\alpha_{u,l}\in \{0, 1\}$. When $\alpha_{u,l}=1$, it denotes the UAV can successfully transmit data packets to the LMD, otherwise $\alpha_{u,l}=0$.

The throughput of data transmissions from UAV $u$ to LMD $l$ can be expressed as
\begin{equation}
R_{u,l}=B_u\log_{2}\Big(1+\frac{p_{u,l}G_{u,l}}{\sum_{i=1,i\neq u}^{U}{p_{i,l}G_{i,l}}+\sigma^2}\Big),
\end{equation}
where $B_u$ denotes the bandwidth of channel from the UAV $u$ to the LMD $l$, $p_{u,l}$ is the transmit power of UAV $u$, and $\sum_{i=1,i\neq u}^{U}{p_{i,l}G_{i,l}}$ is the sum of interference power from other adjacent UAVs, $\sigma^2$ denotes the additive noise power. Therefore, the total throughput of data transmission from UAV $u$ to the LMDs can be expressed as
\begin{equation}
R_{u}=\sum_{l\in \mathcal{L}}{\alpha_{u,l}R_{u,l}}, \quad \forall {u\in\mathcal{U}}.
\end{equation}
\paragraph{LMD-MD link:}
In the LMD-MD link, the available bandwidth is evenly split to $K$ independent wireless channels, denotes as $\mathcal{K}=\{1, 2, ...,k,...,K\}$, and the bandwidth of each channel is $B_k$\upcite{b22}. Let the binary variable $\theta_{l,k}\in\{0,1\}$ denotes that whether the channel $k$ is assigned to the LMD $l$, where $\theta_{l,k}=1$ denotes the channel $k$ is assigned to the LMD $l$, otherwise $\theta_{l,k}=0$. Simultaneously, let the binary variable $\beta_{l,m}\in \{0,1\}$ denotes that association between LMD $l$ and MD $m$, where $\beta_{l,m}=1$ indicates that LMD $l$ selects MD $m$ to deliver data, otherwise $\beta_{l,m}=0$. 

Due to the harsh marine propagation environment, we consider both the large-scale fading of marine channels and the small-scale fading caused by multi-path effect. Defining the channel power gain of LMD $l$ to MD $m$ is $G_{l,m}^{k}={\left| H_{l,m}^{k} \right|}^2F_{l,m}$, where $H_{l,m}^{k}\sim \mathcal{C}\mathcal{N}(0,1)$ is the normalized small-scale Rayleigh fading channel coefficient, and $F_{l,m}$ is the large-scale maritime channel gain under the two-ray reflection model\upcite{b23}, formulated as
\begin{equation}
F_{l,m}=\Big(\frac{\lambda}{4\pi d_{l,m}}\Big)^2\Big[2\sin\Big(\frac{2\pi a_{l}a_{m}}{\lambda d_{l,m}}\Big)\Big]^2,
\end{equation}
where $\lambda$ is the carrier wavelength, $a_l$ and $a_m$ are the height of antennas of LMD $l$ and MD $m$, respectively. The SINR for LMD-MD link is denoted as
\begin{equation}
\gamma_{l,m}^{k}=\frac{p_{l,m}^{k}G_{l,m}^{k}}{{\sum_{j=1,j\neq l}^{L}}{{\theta_{j,k}p_{j,m}^{k}G_{j,m}^{k}}+\sigma^2}},
\end{equation}
where $p_{l,m}^{k}$ is the transmit power from LMD $l$ to MD $m$ on channel $k$, and $\sum_{j=1,j\neq l}^{L}{\theta_{j,k}p_{j,m}^{k}G_{j,m}^{k}}$ is the interference caused by LMD multiplexing on a shared channel $k$. It is required that $\gamma_{l,m}^{k}\geq \gamma_{\text{min}}$ to ensure the successful transmission, where $\gamma_{\text{min}}$ is the required SINR threshold. Therefore, the throughput of LMD $l$ to MD $m$ can be expressed as
\begin{equation}
R_{l,m}^{k}={\theta_{l,k}\beta_{l,m}}B_k\log_{2}(1+\gamma_{l,m}^{k}).
\end{equation}

However, the throughput of LMD $l$ to MD $m$ is limited by the throughput of UAV $u$ to LMD $l$, that is, $R_{l,m}^{*}$ can not exceed the $R_{u,l}$ for one round of data transmission process. Consequently, the throughput between LMD $l$ and MDs can be expressed as
\begin{equation}
\begin{aligned}
R_{l}=\sum_{m\in\mathcal{M}}{R_{l,m}}={\sum_{m\in\mathcal{M}}{\min\{R_{u,l},R_{l,m}^{k}\}}}.
\end{aligned}
\end{equation}

\section{Problem Formulation}
In the mUAV-OIoT, each LMD is only served by one UAV, i.e.,
\begin{equation}
\sum_{u\in\mathcal{U}}\alpha_{u,l}=1, \quad \forall {l\in\mathcal{L}},
\end{equation}
and each MD can only receive data from one LMD, which satisfies
\begin{equation}
\sum_{l\in\mathcal{L}}\beta_{l,m}=1, \quad \forall{m\in\mathcal{M}}.
\end{equation}

Moreover, each LMD is only assigned by one channel, i.e.,
\begin{equation}
\sum_{k\in\mathcal{K}}\theta_{l,k}=1, \quad \forall{l\in\mathcal{L}}.
\end{equation}

When the number of channels is greater than or equal to the number of LMDs, i.e., $K \geq L$, each LMD can be assigned a separate channel to reduce interference, that is, the interference $\sum_{j=1,j\neq l}^{L}{\theta_{j,k}p_{j,m}^{k}G_{j,m}^{k}}=0$. On the contrary, when the number of channels is less than the number of LMDs, i.e., $K \textless L$, each channel is allocated to at least one LMD to enhance resource utilization.

Due to LMDs also act as users and need data transmitted by UAVs, we formulate problem \textbf{P1} as a total throughput maximization problem with the SINR requirement consideration to improve the data volume obtained by all users. The LMD selection $\mathcal{L}$, the UAV-LMD association $\boldsymbol{\alpha}=\{\alpha_{u,l}|\forall {u\in\mathcal{U},l\in\mathcal{L}}\}$,  the LMD-MD association $\boldsymbol{\beta}=\{\beta_{l,m}|\forall {l\in\mathcal{L},m\in\mathcal{M}}\}$, and channel allocation $\boldsymbol{\theta}=\{\theta_{l,k}|\forall {l\in\mathcal{L},k\in\mathcal{K}}\}$ are jointly optimized. Therefore, the problem \textbf{P1} can be formulated as
\begin{alignat}{2}
\textbf{P1}\colon \mathop {{\rm{max}}}\limits_{_{\mathcal{L}, \boldsymbol{\alpha}, \boldsymbol{\beta}, \boldsymbol{\theta}}} \quad & \sum_{u\in \mathcal{U}}R_{u}+\sum_{l\in \mathcal{L}}R_{l} \\
\mbox{s.t.}\quad
&\alpha_{u,l} \in \{0,1\}, \beta_{l,m}\in\{0,1\}, \nonumber \\
&\theta_{l,k}\in\{0,1\}  \quad  \forall {u, l, m, k} \tag{14a}\\
&\sum_{u\in\mathcal{U}}\alpha_{u,l}=1 \quad  \forall{l} \tag{14b}\\
&\sum_{l\in\mathcal{L}}\beta_{l,m}=1 \quad  \forall{m} \tag{14c}\\
&\sum_{k\in\mathcal{K}}\theta_{l,k}=1 \quad  \forall{l} \tag{14d}\\
&\sum_{l\in\mathcal{L}}\theta_{l,k}\leq 1 \quad  \forall{k}, K \geq L \tag{14e}\\
&\sum_{l\in\mathcal{L}}\theta_{l,k}\geq 1 \quad \forall{k}, K \textless L \tag{14f}\\
&\gamma_{l,m}^{k}\geq\gamma_{\text{min}} \quad \forall {l, m, k},  \tag{14g}
\end{alignat} 
where constraint (14a) illustrates the variables $\boldsymbol{\alpha}, \boldsymbol{\beta}, \boldsymbol{\theta}$ are binary variables. Constraint (14b) and (14c) show that each LMD can only associated with one UAV and each MD can only associate with one LMD. Constraint (14d) shows that each LMD can only select one channel to transmit data. When $K \geq L$, each channel can only be allocated to one LMD. Alternatively, each channel can be allocated to at least one LMD, as shown in constraint (14e) and (14f), respectively. Constraint (14g) ensures that the minimum SINR threshold should be satisfied. Obviously, due to the presence of binary variables, the optimization problem \textbf{P1} is a non-convex optimization problem. Therefore, we propose a two-stage method to solve this problem, which will be discussed in the Sec. 4.
    \begin{algorithm}[t]
        
        \caption{HTSM with HLMDS}
        \label{alg:Algorithm 1}
        \LinesNumbered
        
        \KwIn{$\mathcal{U}, \mathcal{L}, \mathcal{M}, \mathcal{K}$}
        
        \KwOut{Total throughput $\sum_{u\in \mathcal{U}}R_{u}+\sum_{l\in \mathcal{L}}R_{l}$.}
        
        {
        \textbf{Stage 1:}
        }

        {
        Obtain the $\mathcal{L}$ according to the HLMDS strategy;
        }

        {
        \textbf{Stage 2:}
        }

        {Obtain the throughput of UAVs and LMDs $\sum_{u\in \mathcal{U}}R_{u}$, according to the KM algorithm;}
        
        {Solve \textbf{P3} by WTHM algorithm;}
        
        {Calculate $\sum_{l\in \mathcal{L}}R_{l}$ according to Eq. (10)};
        
        {Calculate the total throughput};
        
        \textbf{return} $\sum_{u\in \mathcal{U}}R_{u}+\sum_{l\in \mathcal{L}}R_{l}$.
        
    \end{algorithm}
\section{Hypergraph-based Two-Stage Matching}
In this section, we design an HTSM with HLMDS algorithm that consists of two stages. The details of the proposed algorithm are listed in \textbf{Algorithm~\ref{alg:Algorithm 1}}. Specifically, in the first stage, we propose a HLMDS strategy to obtain the set of LMDs. In the second stage, we decompose \textbf{P1} into two independent sub-problems to be solved separately. Sub-problem \textbf{P2} optimizes the association relationship among UAVs and LMDs, maximizing the throughput of UAVs and LMDs. It is a classic one-to-many matching problem. We use the weighted bipartite optimal matching algorithm, i.e., Kuhn-Munkres (KM) algorithm, to solve the sub-problem \textbf{P2}. Sub-problem \textbf{P3} optimizes the channel allocation and the association among LMDs and MDs, maximizing the total throughput of LMD-MD links. We transform it into a maximum weighted three-dimensional hypergraph matching problem and propose a WTHM algorithm.
    \begin{algorithm}[t]
        
        \caption{HLMDS Strategy}
        \label{alg:Algorithm 2}
        \LinesNumbered
        
        \KwIn{The number of MDs $M^{\text{ini}}$, the distance matrix $D$ for all MDs;}
        
        \KwOut{The set of LMDs $\mathcal{L}$;}

        \For {all $m,m^{*}\in \mathcal{M}^{\text{ini}}$} 
        {
          Calculate the distance  $d_{m,m^{*}}$ between MD $m$ and $m^{*}\in \mathcal{M}^{\text{ini}}/m$\; 
       \If { $d_{m,m^{*}}$ $\leq$ $d_{\text{max}}$}
        {   
             MD $m^{*}$ is connected to MD $m$, i.e., joining the neighbor set of $m$'s $neigh(m)$, and obtaining the set $S(m)$;
        }
          Calculate the intersection $E_{m,m^{*}}$ between $S(m)$ and $S(m^{*})$;
        
        \If {$|E_{m,m^{*}}|>1$}
        {
           $E_{m,m^{*}}$ joins a family $\mathcal{E}$, i.e., the family of hyperedge $E_{m,m^{*}}$;
        }
          Calculate the intersection for any two hyperedges;
        }
        
        \textbf{return} $\mathcal{L}$
        
    \end{algorithm}
\subsection{HLMDS Strategy}
Due to its ability to handle an arbitrary number of nodes, hypergraph is more flexible than traditional graphs and has important role in many application scenarios. At the beginning of the time slot, i.e., $|\mathcal{L}|=0$, a hypergraph $\mathcal{H}=(\mathcal{M}^{\text{ini}}, \mathcal{E})$ is constructed based on the association relationships among all MDs. Then, the set of LMDs is determined by the common intersecting points between hyperedges in the constructed hypergraph. The details of HLMDS strategy are shown in \textbf{Algorithm~\ref{alg:Algorithm 2}}.

For all MDs, the distance matrix between two MDs is obtained based on their coordinates. To determine a communication link between two MDs $m$ and $m^{*}$, we compare their distance $d_{m,m^{*}}$ with a given threshold. If $d_{m,m^{*}}\leq d_{\text{max}}$, then a link exists between MD $m$ and MD $m^{*}$. Let $S(m)=\{m,m^{*}|m^{*}\in neigh(m)\}$, where $neigh(m)$ denotes the set of MDs that can establish communication links with MD $m$. Then, the intersection of the sets obtained for all MDs is calculated. If the number of elements in the intersection is equal to 1 or if it is 0, the intersection is deleted. Otherwise, it is retained. Then we can obtain the set of hyperedges, 
\begin{equation}
\begin{aligned}
\mathcal{E}=\{&E_{m,m^{*}}=S(m)\cap S(m^{*})|\forall m,m^{*}\in \mathcal{M}^{\text{ini}},\\ &\left| E_{m,m^{*}} \right|>1\}.
\end{aligned}
\end{equation}

Finally, by taking the intersection of every two hyperedges, the common nodes between two hyperedges can be obtained, denoted as the set of LMDs $\mathcal{L}$.

After the processing of \textbf{Algorithm~\ref{alg:Algorithm 2}}, we decompose the set of MDs at the beginning of each time slot into two sets, i.e., the set of LMDs $\mathcal{L}$ and the set remaining MDs $\mathcal{M}$. Thus, we can decompose the original problem \textbf{P1} into two independent sub-problems, namely the UAV-LMD association optimization sub-problem and the LMD-MD association and channel allocation optimization sub-problem.

\subsection{UAV-LMD Association Optimization}
Based on the set of LMDs $\mathcal{L}$ obtained from the HLMDS strategy, sub-problem \textbf{P2} can be formulated as follows.
\begin{alignat}{1}
\textbf{P2}\colon \mathop {{\rm{max}}}\limits_{_{\boldsymbol{\alpha}}} \quad & \sum_{u\in \mathcal{U}}\sum_{l\in \mathcal{L}} \alpha_{u,l}R_{u,l} \\
\mbox{s.t.}\quad
&\alpha_{u,l}\in\{0,1\} \quad \forall u,l \tag{16a} \\
&\text{(14b)}. \nonumber
\end{alignat} 

Obviously, \textbf{P2} is a 0-1 linear programming, and can be regarded as an optimal matching problem of weighted bipartite graph, which is conducive to solving it efficiently. We define a bipartite graph $\mathcal{G}=(\mathcal{\overline {V}}, \mathcal{\overline {E}}, \mathcal{\overline {R}})$. The set of vertices is denoted as $\mathcal{\overline {V}}=(\mathcal{U}, \mathcal{L})$, where $\mathcal{U}$ is the set of UAVs and $\mathcal{L}$ is the set of LMDs. $\mathcal{\overline {E}}$ is the set of edges between the UAV and the LMD. $\mathcal{\overline {R}}$ is the weight matrix. In this work, we adopt the KM algorithm to handle the UAV-LMD matching problem since it is suitable to solve the weighted matching problem. The KM algorithm transforms the max-weight matching optimization problem into a combinatorial optimization problem of finding the ideal match.

\subsection{LMD-MD Association and Channel Allocation Optimization}
The throughput between LMD and MDs is limited by the throughput between UAV and LMDs. Since the maximum throughput between UAV and LMDs is obtained by solving the sub-problem \textbf{P2}, we cope with the following sub-problem \textbf{P3} to determine the LMD-MD association relationship and channel allocation and obtain the maximum throughput between LMD and MDs by Eq.(10). Sub-problem \textbf{P3} is denoted as 
\begin{alignat}{2}
\textbf{P3}\colon \mathop {{\rm{max}}}\limits_{_{\boldsymbol{\beta}, \boldsymbol{\theta}}} \quad & \sum_{l\in \mathcal{L}}{\sum_{k\in \mathcal{K}}{\sum_{m\in \mathcal{M}}}{\theta_{l,k}\beta_{l,m}B_k\log_{2}(1+\gamma_{l,m}^{k})}} \\
\mbox{s.t.}\quad
&\beta_{l,m}\in\{0,1\}, \theta_{l,k}\in\{0,1\}  \quad \forall l, m, k\tag{17a}\\
&(14\text{c}), (14\text{d}), (14\text{e}), (14\text{f}), (14\text{g}). \nonumber 
\end{alignat}

It is obvious that the problem \textbf{P3} is an NP-hard 0-1 nonlinear programming problem. The complexity will rise as there are more links if the exhaustive search approach is applied. The theory of hypergraphs states that objects that share an attribute feature belong to the same set and that nodes in the same set are completely connected. Clustering heterogeneous nodes and resolving joint optimization issues are made easier by hypergraphs.\upcite{b26}. We use hypergraph theory to restate the above problem. Giving a binary matrix $\boldsymbol{\zeta}=[\zeta_{l,m,k}\in \{0,1\}]_{L\times M\times K}$, where $\zeta_{l,m,k}=1$ means that LMD $l$ uses the $k$-th channel to transmit data to MD $m$, i.e.,
\begin{equation}
\zeta_{l,m,k}=
\left\{
        \begin{array}{lr}
             1, &  \beta_{l,m}=\theta_{l,k}=1, \\
             0, &  \text{otherwise}.\\
             \end{array}
\right.
\end{equation}

Let the weight matrix of hyperedges is
\begin{equation}
\boldsymbol{W}=[w_{l,m,k}]_{L\times M\times K}=B_k\log_{2}(1+\gamma_{l,m}^{k}).
\end{equation}  
Then, problem \textbf{P3} can be transformed into a maximum weighted 3D hypergraph matching problem \textbf{P4}, i.e.,
\begin{alignat}{2}
\textbf{P4}\colon \mathop {{\rm{max}}}\limits_{_{\boldsymbol{\zeta}}} \quad & \sum_{l\in \mathcal{L}}{\sum_{m\in \mathcal{M}}}{\sum_{k\in \mathcal{K}}}{\zeta_{l,m,k}w_{l,m,k}} \\
\mbox{s.t.}\quad
&\text{(14g)} \nonumber  \\
&\zeta_{l,m,k}\in\{0,1\} \quad  \forall l, m, k \tag{20a}\\
&\sum_{l\in \mathcal{L}}{\sum_{k\in \mathcal{K}}}{\zeta_{l,m,k}}=1 \quad \forall m \tag{20b}\\
&\sum_{k\in \mathcal{K}}{\sum_{m\in \mathcal{M}}}{\zeta_{l,m,k}}=1 \quad \forall l \tag{20c}\\
&\sum_{l\in \mathcal{L}}{\sum_{m\in \mathcal{M}}}{\zeta_{l,m,k}} \leq 1 \quad \forall k, K \geq L \tag{20d}\\
&\sum_{l\in \mathcal{L}}{\sum_{m\in \mathcal{M}}}{\zeta_{l,m,k}} \geq 1 \quad \forall k, K \textless L, \tag{20e}
\end{alignat}
where the set of vertices in hypergraph is $\mathcal{V}=\mathcal{L} \cap \mathcal{M} \cap \mathcal{K}$, and these three sets are independent. The set of hyperedges is $\mathcal{E}=\{e=(l,m,k), \forall {l\in\mathcal{L},m\in\mathcal{M},k\in\mathcal{K}}\}$. Each hyperedge consists of one LMD, one MD, and one channel. It is evident that the objective of optimization problem \textbf{P4} is to determine a set of hyperedges $\mathcal{E}^{opt} \subseteq \mathcal{E}$ that maximizes the sum of their weights.

    \begin{algorithm}[t]
        
        \caption{WTHM Algorithm}
        \label{alg:Algorithm 3}
        \LinesNumbered
        
        \KwIn{$\mathcal{L}, \mathcal{M}, \mathcal{K}$;}
        
        \KwOut{$\boldsymbol{\zeta}$, $\boldsymbol{W}$;}

        {
        Initialize $\boldsymbol{W}=\boldsymbol{0}$ and $\boldsymbol{\zeta}=\boldsymbol{1}$;
        }  
        
        {
        \STATE \textbf{Step 1}: Remove the edges of in the original hypergraph that do not satisfy the constraint \text{(14g)}, and obtain the feasible hypergraph $\mathcal{H}^{\text{feasible}}(\mathcal{V},\hat{\mathcal{E}})$;
       
        \STATE \textbf{Step 2}: The matching process for LMDs;
        }

        \For {$l\in \mathcal{L}$}
        {
        Construct neighbor MDs' set $\mathcal{M}_l$, neighbor channels' set $\mathcal{K}_l$, and calculate $w_{l,m,k}$ of each hyperedge;
        }
        {
        \STATE \textbf{Step 3}: The matching process for channels;
        }

        \If {$K\textless L$}
        {
        \For {The unmatched channel $\hat{k}\in \mathcal{K}$}
        {
        $w_{l,m,\hat{k}}=B_{\hat{k}}\log_{2}(1+\gamma_{l,m}^{\hat{k}})$;
        }
        \If {There exists a channel $k \neq \hat{k}$ satisfies $w_{l,\mathcal{M}_l,\hat{k}} \textgreater w_{l,\mathcal{M}_l,{k}}, \forall l \in \mathcal{L}$}
        {
        $(l,\mathcal{M}_l,\hat{k}) \gets (l,\mathcal{M}_l,k)$;
        }}
        \Else 
        {
        \For {The channel $\hat{k}\in \mathcal{K}$}
        {
        \If {$\sum_{l\in \mathcal{L}}{\sum_{m\in \mathcal{M}}}{\zeta_{l,m,k}} \textgreater 1$}
        {
        Matching the $l$ with the maximum weight;
        }
        }
        \For {The unmatched channel $\hat{k}\in \mathcal{K}$}
        {
         \If {There exists a channel $k \neq \hat{k}$ satisfies $w_{l,\mathcal{M}_l,\hat{k}} \textgreater w_{l,\mathcal{M}_l,{k}}, \forall l \in \mathcal{L}$}
        {
        $(l,\mathcal{M}_l,\hat{k}) \gets (l,\mathcal{M}_l,k)$;
        }
        \Else 
        {
        The channel $\hat{k}$ does not match;
        }
        }
        }
        {
        \STATE \textbf{Step 4}: The matching process for MDs;
        }
        
        \While {There exists an unmatched MD $m'$}
        {
        Find an LMD $l' \in \mathcal{L}$ among all the matched hyperedges to match, such that for any LMD $l \in \mathcal{L}$ and $l \neq l'$ satisfies Eq. (21);
        }
    
        \textbf{return} $\boldsymbol{\zeta}$, $\boldsymbol{W}$.
        
    \end{algorithm}
As the problem size grows (e.g., a high number of nodes), the time complexity of the traditional Hungarian algorithm increases exponentially, leading to it unsuitable for solving the 3D hypergraph matching problems. Therefore, for 3D hypergraph matching problems with large scale and complexity, using the optimized hypergraph matching algorithm can solve the problem efficiently and accurately.

To solve this problem, we propose a WTHM algorithm as shown in \textbf{Algorithm~\ref{alg:Algorithm 3}}. Specifically, we initialize the binary matrix $\boldsymbol{\zeta}=[\zeta_{l,m,k}=1]_{L\times M\times K}$ to construct a  complete three-dimensional hypergraph, called the original hypergraph. In the original hypergraph, three independent sets form a complete graph, meaning that for a point in one set, there exists an edge connecting it with all points in the other two sets. 
\begin{figure*}[ht]
\centering 
{\includegraphics[width=0.65\textwidth]{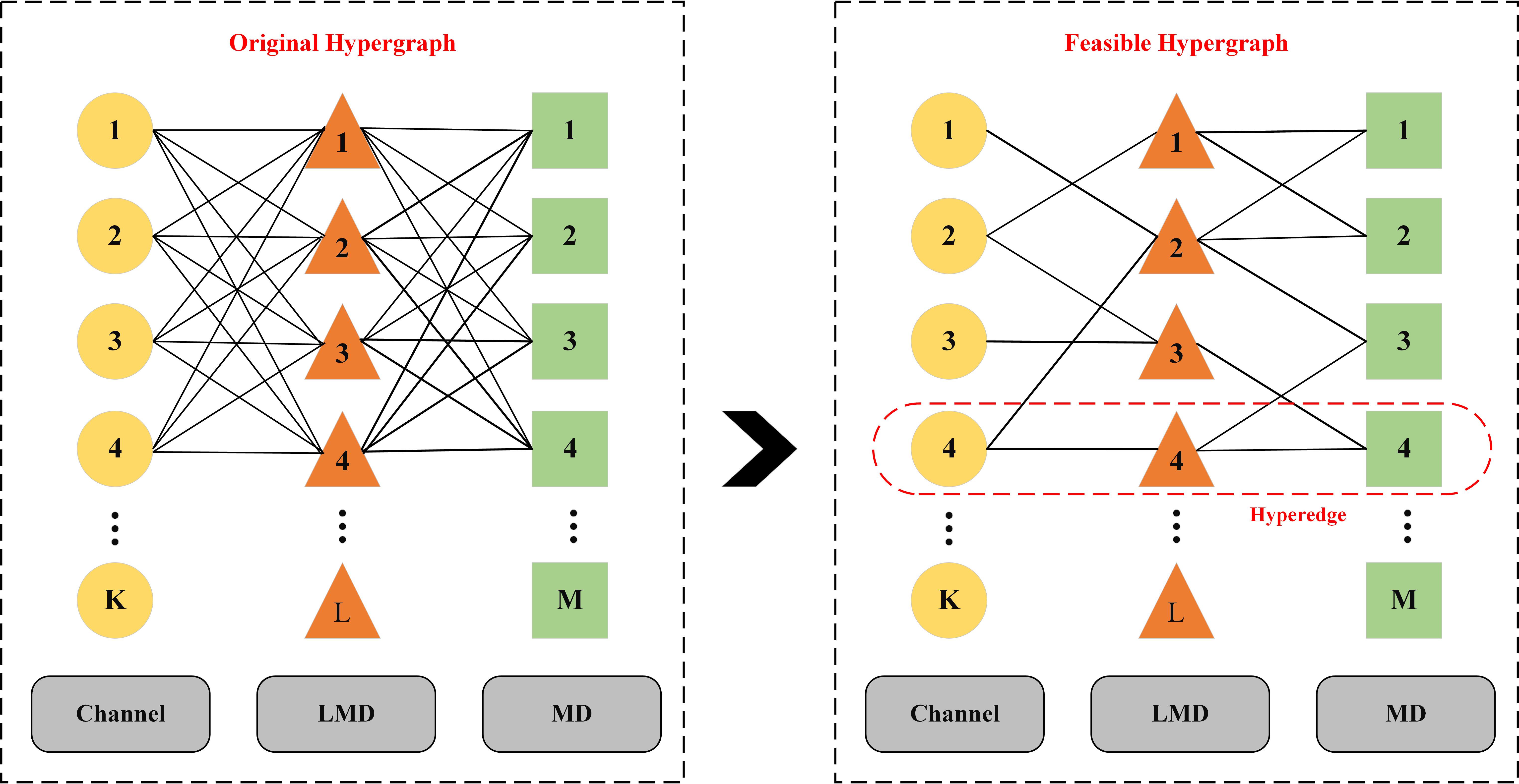}}
\caption{The illustration of original hypergraph and feasible hypergraph.}
\label{fig.3}
\end{figure*}
In the first step of the algorithm, according to the SINR requirement constraint (14g), if hyperedges in the original hypergraph are not satisfy the constraint, thses hyperedges are removed. Otherwise, these hyperedges are reserved and called feasible hyperedges, denote as $\hat{\mathcal{E}}=\{\hat{e}=(l,m,k), \forall {l\in\mathcal{L},m\in\mathcal{M},k\in\mathcal{K}} \}$. For the deleted hyperedges, we set the corresponding entry in the binary matrix to 0. Therefore, we obtain a feasible hypergraph, denoted as $\mathcal{H}^{\text{feasible}}(\mathcal{V},\hat{\mathcal{E}})$. Fig. \ref{fig.3} shows the illustration of the original hypergraph and the feasible hypergraph.

In the second step, we can get the matching relationship of all LMDs based on the feasible hypergraph. For each LMD $l$, creating a set $\mathcal{M}_l$ containing all the related MDs and a set of $\mathcal{K}_l$ containing the related channels, denote as $\mathcal{M}_l=\{m \in \mathcal{M}|\beta_{l,m}=1\}$ and $\mathcal{K}_l=\{k \in \mathcal{K}|\theta_{l,k}=1\}$, respectively. Then we obtain the weight of hyperedge $\hat{e}=(l,m,k)$ in the feasible hypergraph, i.e. $w_{l,m,k}$.

In the third step, we describe the matching process of channels when the association relationship between LMD $l$ and set $\mathcal{M}_l$ is known. For the channel $k$, we consider two cases. The first case is $K < L$, we adopt the strategy to ensure that each channel $\hat{k}$ is connected to at least one LMD $l$. For the channel $\hat{k}$ match, it is necessary to determine whether an LMD $l$ has already been associated with the channel. If not, compare the weight $w_{l,m,\hat{k}}$ of the edge between channel $\hat{k}$ and any LMD. If there exists a channel $k \neq \hat{k}$ such that $w_{l,\mathcal{M}_l,\hat{k}} \textgreater w_{l,\mathcal{M}_l,{k}}, \forall l \in \mathcal{L}$, replace the original matching hyperedge $(l,\mathcal{M}_l,k)$ with $(l,\mathcal{M}_l,\hat{k})$. In the second case, where $K \geq L$, we adopt a strategy of connecting each channel $\hat{k}$ to at most one LMD $l$. In this case, when matching channel $\hat{k}$, if multiple LMDs are already matched with channel $\hat{k}$, we need to select the LMD $l$ with the maximum weight as its match, i.e., $w_{l,\mathcal{M}_l,\hat{k}}=\max \{w_{l,\mathcal{M}_l,k}|\forall l \in \mathcal{L}\}$. For unmatched channel $\hat{k}$, if there exists a channel $k \neq \hat{k}$ that satisfies $w_{l,\mathcal{M}_l,\hat{k}} \textgreater w_{l,\mathcal{M}_l,{k}}, \forall l \in \mathcal{L}$, the original matching hyperedge $(l,\mathcal{M}_l,k)$ is replaced by hyperedge $(l,\mathcal{M}_l,\hat{k})$. Otherwise, this channel does not need to be matched.

After the aforementioned process, if there still exists an unmatched MD $m'$, we find an LMD $l' \in \mathcal{L}$ among all the matched hyperedges to match it, such that for any LMD $l \in \mathcal{L}$ and $l \neq l'$ satisfies
\begin{equation}
\begin{aligned}
&\sum_{l\in \mathcal{L}}{\sum_{m\in \mathcal{M},m \neq m'}}{\sum_{k\in \mathcal{K}}}{\zeta_{l,m,k}w_{l,m,k}}+{\zeta_{l',m',k}w_{l',m',k}} \\
&\geq \sum_{l\in \mathcal{L}}{\sum_{m\in \mathcal{M},m \neq m'}}{\sum_{k\in \mathcal{K}}}{\zeta_{l,m,k}w_{l,m,k}}+{\zeta_{l,m',k}w_{l,m',k}}.
\end{aligned}
\end{equation}

Finally, the throughput between LMDs and MDs is determined based on the matching results and Eq.(10). Compared with greedy matching algorithm, our proposed WTHM algorithm takes into account the weights of each hyperedge and matches according to these weights to get better matching results.

\section{Simulation Results}
In this section, we conduct in-depth simulations to assess the proposed HTSM with HLMDS algorithm. Simulation results are offered to compare with the performance of other benchmark algorithms, i.e., HTSM without HLMDS algorithm, HG with HLMDS algorithm and HG without HLMDS algorithm in the total throughput.
\begin{table}
\renewcommand{\arraystretch}{1.4}
\caption{SIMULATION PARAMETERS}
\label{table 2}
\centering
\begin{tabular}{p{6cm} c}
\\
\hline
\textbf{Parameters} & \textbf{Values}\\
\hline
The bandwidth of each UAV used to serve LMDs, $B_u$ & 1 MHz\\
The bandwidth of each LMD used to serve MDs, $B_k$ & 0.1 MHz\\
Maximum transmit power of UAV, $p_u$& 1 W\\
Maximum transmit power of LMD, $p_l$ & 1 W\\
Number of UAVs & 2-6\\
Number of all MDs & 20-50\\
Number of channels & 10\\
Carrier wavelength, $\lambda$ & 0.15 m\\
Height of antenna LMD and MD, $a_l, a_m$& 5 m\\
\hline
\end{tabular}
\end{table}
\subsection{Parameter Settings}
In the scenario of the mUAV-OIoT, MDs are randomly distributed in the offshore area with a range of 10 km $\times$ 10 km. At the beginning of each slot, the number of MDs is set from 20 to 50. When LMDs are determined from these MDs, the sum of the number of LMDs and the unselected MDs is equal to the number of MDs at the beginning of each slot. UAVs are uniformly distributed above the sea surface with a hovering height of $z_u=$120 m. The SINR threshold $\gamma_{\text{min}}$ is set from 5 dB to 30 dB. Other parameters are shown in Table ~\ref{table 2}.

The total throughput refers to the overall amount of data transmitted within a unit of time across the mUAV-OIoT. To demonstrate the effectiveness of the proposed algorithm, the following algorithms are selected as comparison benchmarks.

1) \textbf{HTSM without HLMDS algorithm}: LMDs are determined randomly and the number of LMDs is the same as that of the HLMDS strategy.

2) \textbf{Hungarian algorithm and Greedy 3D matching (HG) with HLMDS algorithm}: LMDs are determined by HLMDS strategy. The traditional Hungarian algorithm\upcite{b27} is used to optimize the matching among UAVs and LMDs, and the greedy 3D matching\upcite{b28} is used to optimize the matching among LMDs and MDs.

3) \textbf{HG without HLMDS algorithm}: LMDs are determined randomly, and HG algorithm is used to maximize the total throughput.

\subsection{Numerical Results}
\begin{figure}[t]
\centering 
{\includegraphics[width=0.47\textwidth]{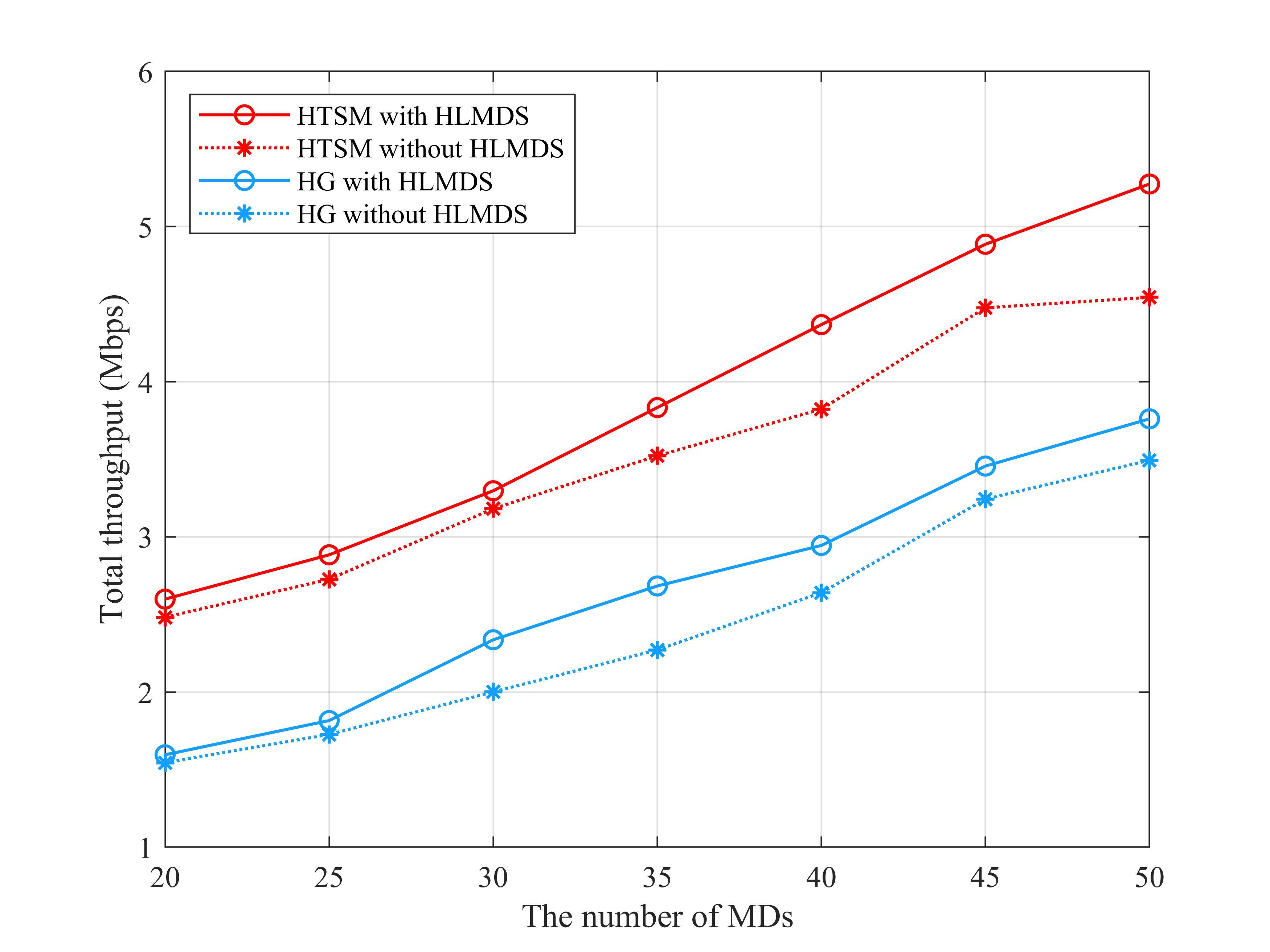}}
\caption{The total throughput varies with the number of MDs.}
\label{fig.4}
\end{figure}

\begin{figure}[t]
\centering 
{\includegraphics[width=0.47\textwidth]{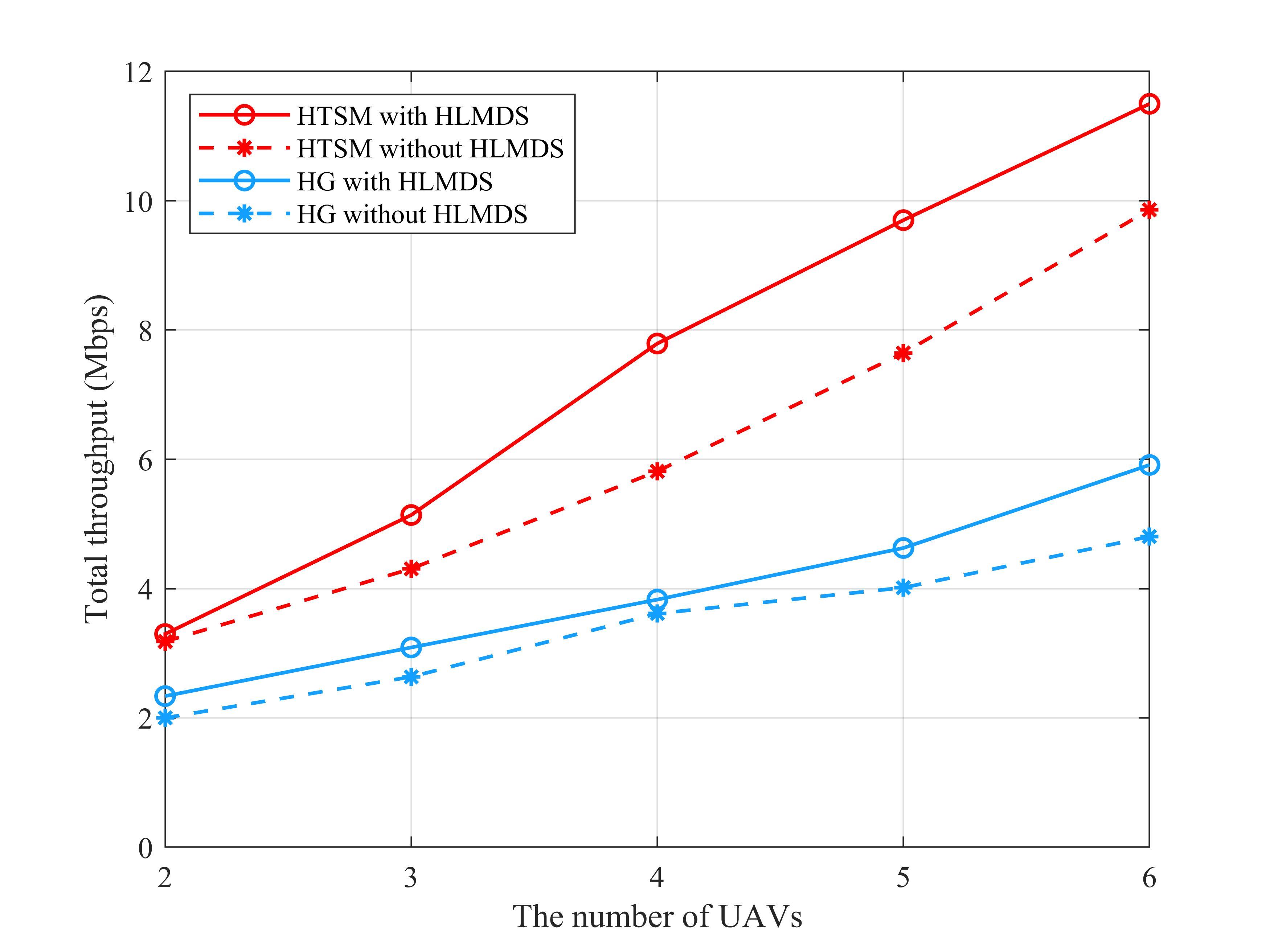}}
\caption{Effects of the number of UAVs on the total throughput.}
\label{fig.5}
\end{figure}

\begin{figure}[!t]
\centering
\subfigure[]{{\includegraphics[width=0.47\textwidth]{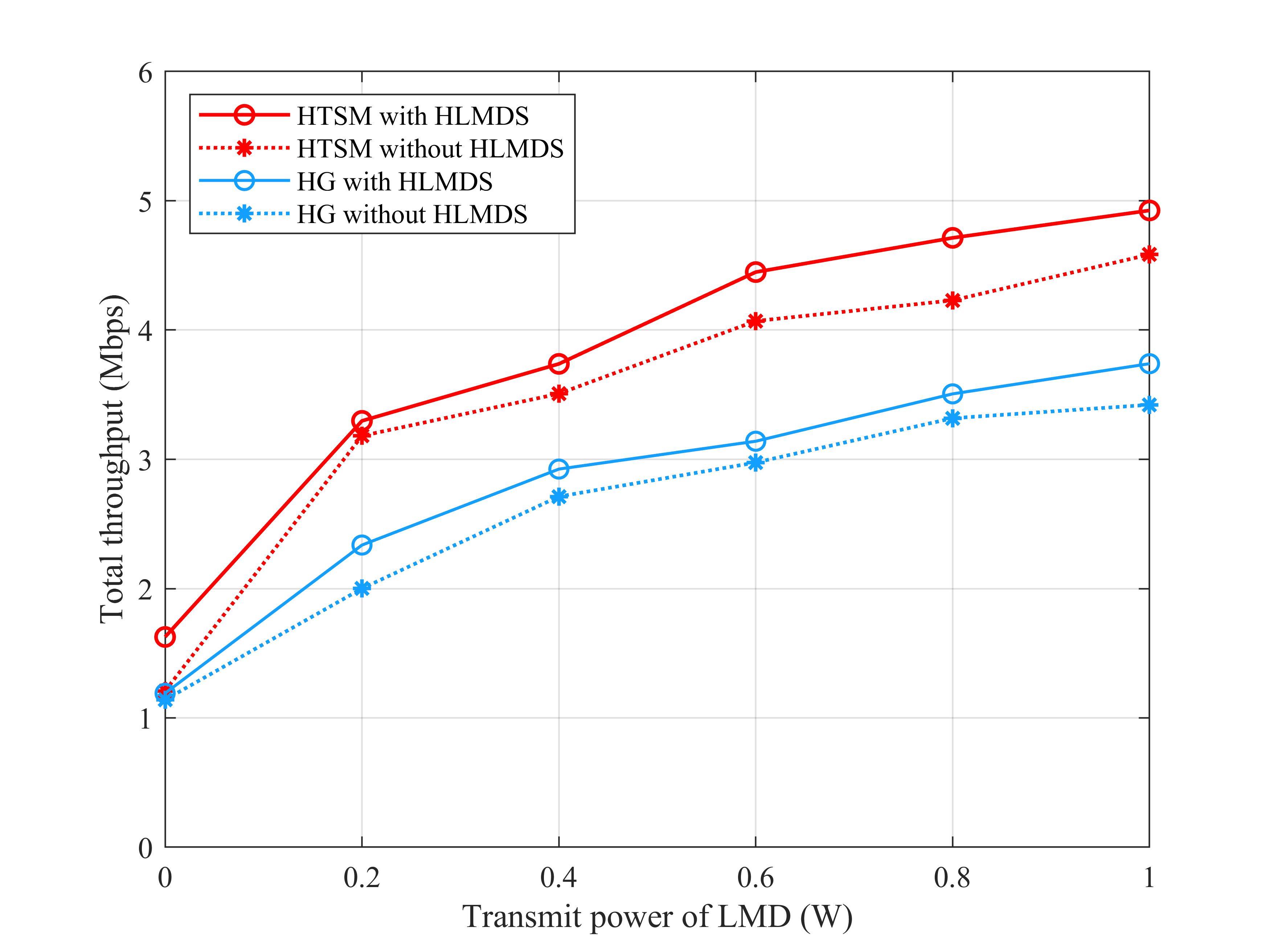}}%
\label{fig.6(a)}}
\hfil
\subfigure[]{{\includegraphics[width=0.47\textwidth]{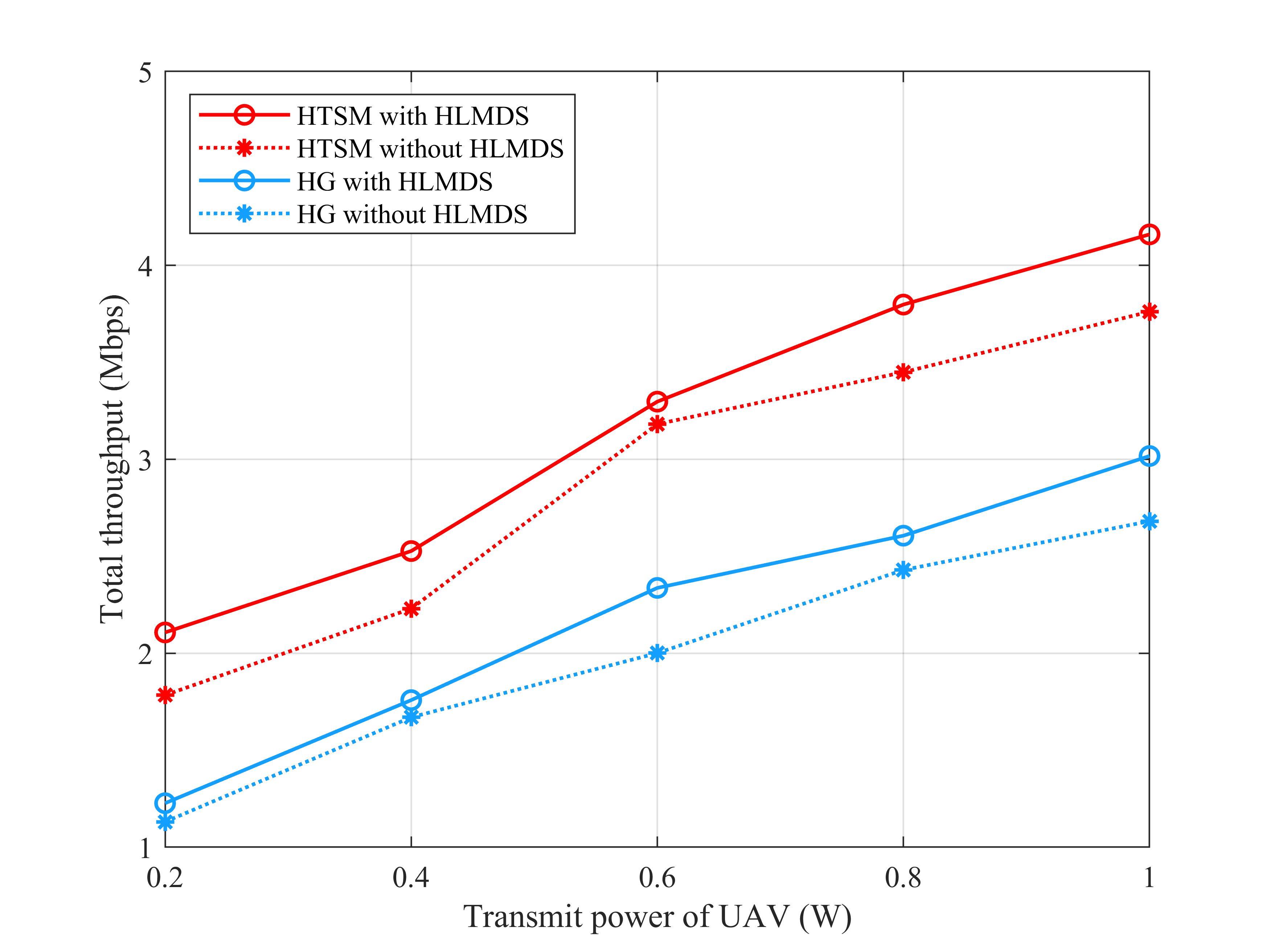}}%
\label{fig.6(b)}}
\caption{The total throughput comparison with different transmit power. (a) Transmit power of LMDs. (b) Transmit power of UAVs.}
\label{fig.6}
\end{figure}

\begin{figure}[t]
\centering 
{\includegraphics[width=0.47\textwidth]{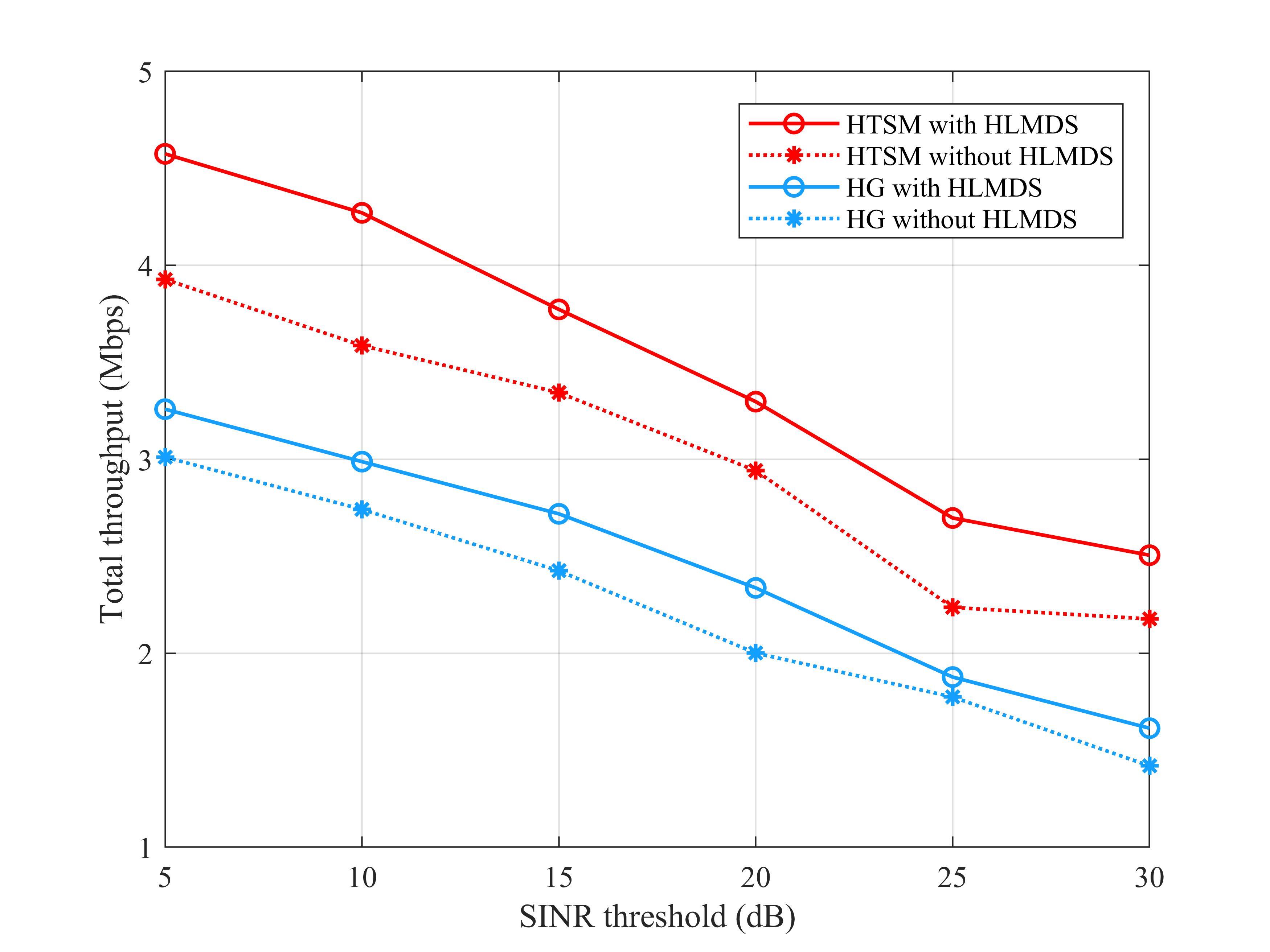}}
\caption{The total throughput comparison with different SINR threshold.}
\label{fig.7}
\end{figure}

\begin{figure}[!t]
\centering
\subfigure[]{{\includegraphics[width=0.47\textwidth]{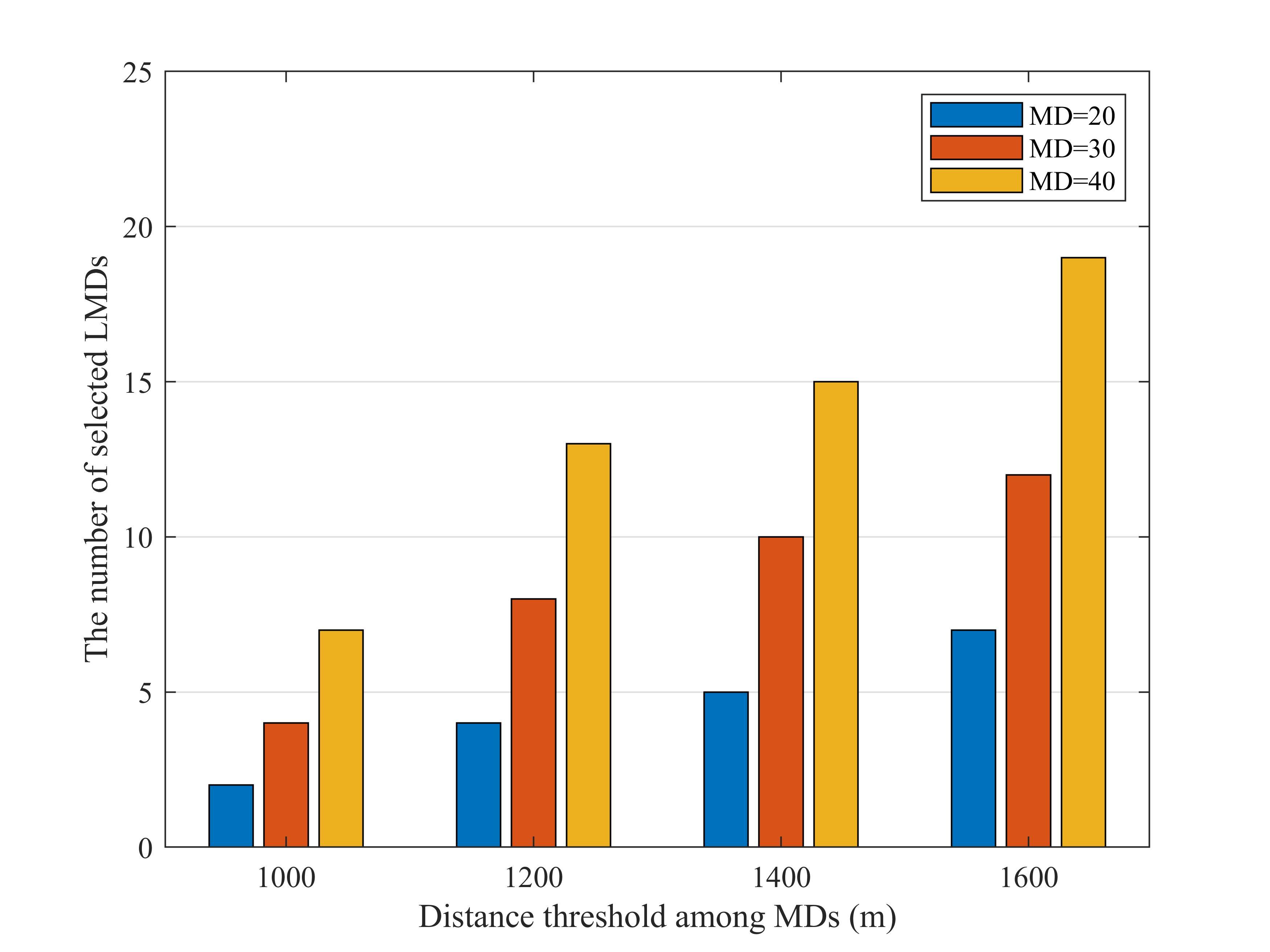}}%
\label{fig.8(a)}}
\hfil
\subfigure[]{{\includegraphics[width=0.47\textwidth]{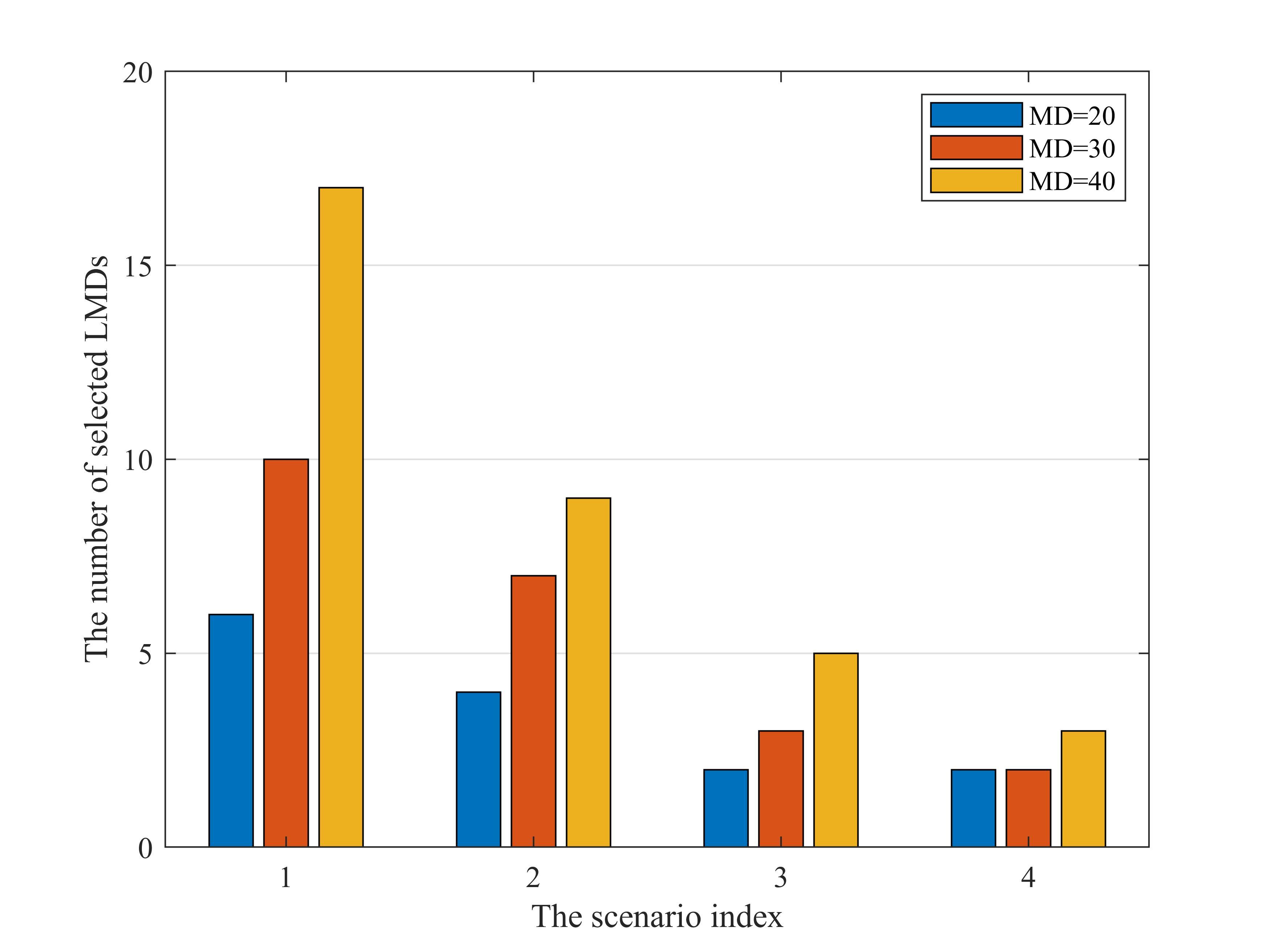}}%
\label{fig.8(b)}}
\caption{The number of selected LMDs with different MD numbers. (a) Distance threshold among MDs. (b) The scenario index.}
\label{fig.8}
\end{figure}

To compare the performance of different algorithms, we analysis the total throughput and the number of LMD. The simulation results are shown in Fig. \ref{fig.4} to Fig. \ref{fig.8}.

The total throughput of the mUAV-OIoT increases with the increase of the number of MDs at the beginning of the time slot, as shown in Fig. \ref{fig.4}. With the same LMD selection strategy, our proposed HTSM algorithm can achieve higher throughput than HG algorithm. For the same matching algorithm, the throughput obtained using the HLMDS strategy is always higher than that obtained using random selection strategy.

Setting the number of MDs as 30 at the beginning of the time slot. As shown in Fig. \ref{fig.5}, the total throughput increases with the growth of the number of UAVs, and the HTSM with HLMDS algorithm achieves a higher throughput. Compared with Fig. \ref{fig.4}, increasing the number of UAVs has a greater impact on the total throughput than increasing the number of MDs. The reason is that when the number of UAVs increases, the throughput of UAV-LMD links is significantly improved, thereby increasing the throughput of LMD-MD links. However, if only the number of MDs increases, the throughput of LMD-MD links is still limited by the throughput of UAV-LMD links.
\begin{table}[t]
\renewcommand{\arraystretch}{1.4}
\caption{SCENARIO SETTINGS}
\label{table 3}
\centering
\begin{tabular}{cc}
\\
\hline
\textbf{Scenario indexes} & \textbf{Area ($\text{km}^2$)}\\
\hline
1 & 100\\
2 & 225\\
3 & 400\\
4 & 625\\
\hline
\end{tabular}
\end{table}

In Fig. \ref{fig.6}, we investigate the influences of the transmit power $p_u$ and $p_l$ in terms of the total throughput, respectively. In Fig. \ref{fig.6(a)}, we observe that the total throughput of all algorithms increase with transmit power of LMDs. With the same transmit power of LMDs, the total throughput of our proposed algorithm is higher than that of other algorithms. When the transmit power of the LMD is 0w, the throughput among LMDs and MDs is 0, and only the transmission among UAVs and LMDs occurs, with small differences among the different algorithms. As the transmit power of the LMD increases from 0w to 0.2w, the growth rate is significant, due to the data packets are transmitted to MDs. In Fig. \ref{fig.6(b)}, it can be observed that as the transmit power of the UAV increases, the total throughput achieved by employing the HTSM and HG algorithms also increases. Furthermore, the HTSM algorithm exhibits superior performance compared to the HG algorithm. Hence, increasing the transmit power of UAVs can effectively enhance the total throughput of the mUAV-OIoT. However, considering the limited energy of UAVs, it becomes crucial to appropriately set the transmit power of UAVs to strike a balance between maximizing throughput and minimizing energy consumption, leading to improved energy-efficiency in the network ultimately.

Fig. \ref{fig.7} shows the trend of total throughput under different algorithms as the SINR threshold changes. The number of MDs is set to 30. Obviously, with the same SINR threshold, the throughput achieved by the HTSM algorithm is significantly higher than that achieved by the HG algorithm. It can be observed that as the SINR threshold increases from 5dB to 30dB, the total throughput of the system gradually decreases. It is worth noting that in this paper, the change in SINR only affects the throughput between the LMD and MD since the mUAV-OIoT only considers the SINR threshold of the MDs.

In Fig. \ref{fig.8(a)}, we compare the relationship between the number of selected LMDs by HLMDS strategy and the distance threshold $d_\text{max}$ under different numbers of MDs. As the distance threshold increases, there is a noticeable rise in the number of selected LMDs. This can be attributed to the fact that an increase in the distance threshold allows for the establishment of more links among MDs, leading to a larger number of intersection points among hyperedges. Consequently, this leads to an elevated selection of LMDs within the mUAV-OIoT. Fig. \ref{fig.8(b)} indicates the number of selected LMDs for different scenarios, where the settings for the scenarios are shown in Table ~\ref{table 3}. Similarly, with a fixed number of MDs, decreasing the area of the offshore under consideration leads to a denser distribution of MDs, resulting in an increased number of intersections among hyperedges. Consequently, this increase in intersections leads to a higher number of LMDs.
\begin{figure}[t]
\centering 
{\includegraphics[width=0.47\textwidth]{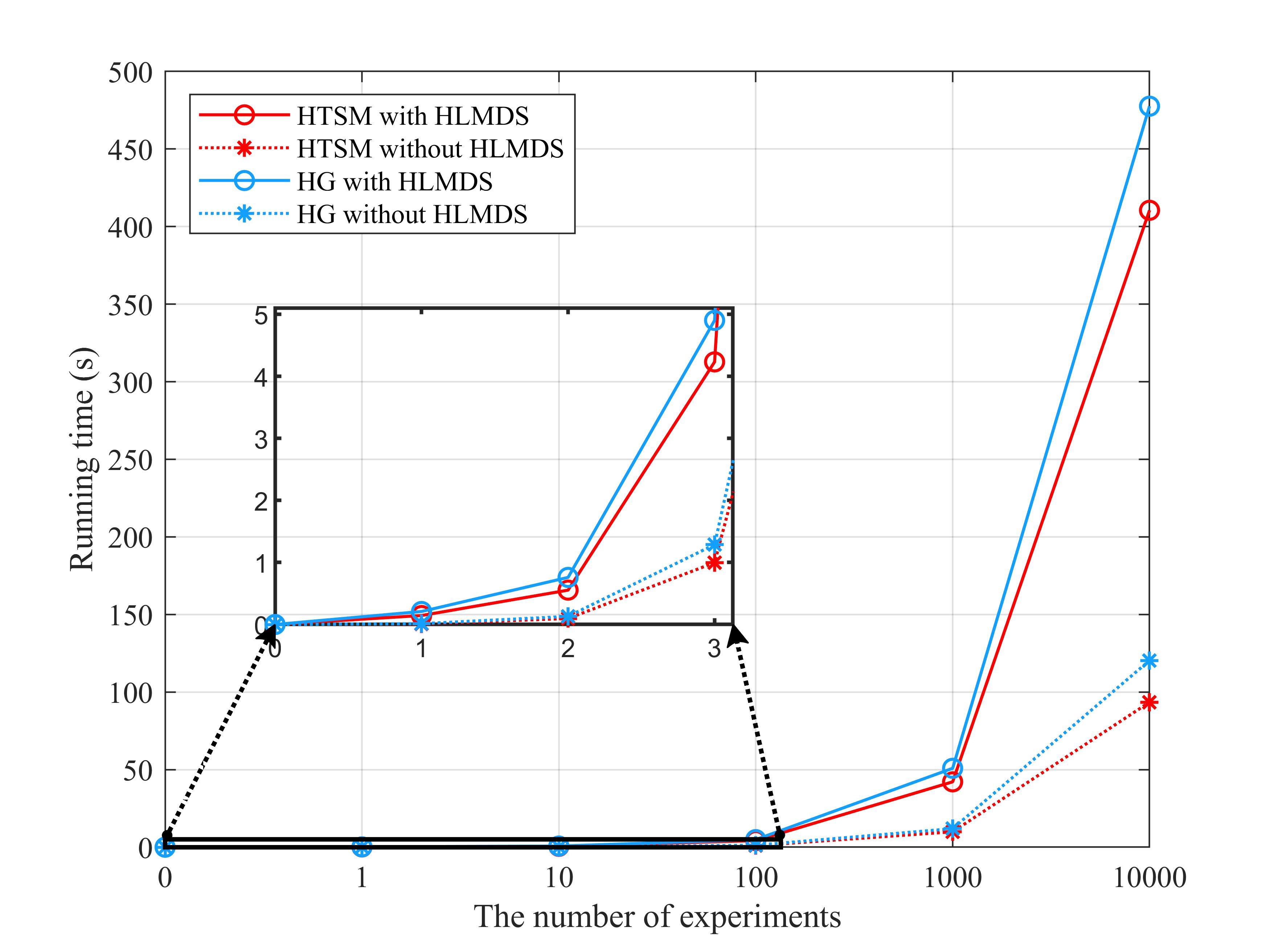}}
\caption{Running time versus the number of experiments.}
\label{fig.9}
\end{figure}

Fig. \ref{fig.9} shows the running time versus the number of experiments. From the point of view of matching algorithms, Under the same LMD selection strategy, the running time of our proposed matching algorithm is always smaller than that of HG matching algorithm. For example, when the number of experiments is 10,000, the running time of the proposed HTSM with HLMDS algorithm is 410.5 s, and the running time of HG with HLMDS algorithm is 477.6 s, 67.1 s higher than that of HTSM with HLMDS algorithm. From the point of view of LMDs selection strategy, HLMDS strategy (solid line) consumes more running time than the random selection strategy (dashed line). However, the main purpose of this paper is to improve the total throughput of the mUAV-OIoT network, the analysis of the time complexity of the algorithm is to show that the proposed algorithm can save the running time under the premise of significantly improving the network throughput. 
\section{Conclusion}
In this paper, we have investigated a mUAV-OIoT that consists of a BS, multiple UAVs and multiple MDs. By considering the interference and limited capabilities of UAVs, we have presented a total throughput maximization problem by jointly optimizing the channel allocation, LMD selection, the UAV-LMD association and the LMD-MD association. As a non-convex problem, we have employed an HTSM algorithm. Specifically, an HLMDS strategy has been designed to optimize the set of LMDs, thereby decomposing the original problem into two independent sub-problems. Then, the KM algorithm has been used to solve the UAV-LMD association, and the WTHM algorithm has been proposed to solve the LMD-MD association and channel allocation. Numerical results have shown that the HTSM algorithm outperforms other benchmarks in the throughput. For the future work, the energy consumption of UAVs and MDs will be introduced in the problem for a more practice scenario, thereby further enhancing the energy-efficiency of the mUAV-OIoT.

\vskip 2mm
\large
\noindent
\textbf{Acknowledgment}
\vskip 2mm

\Acknow
\noindent
The work was supported in part by the National Natural Science Foundation of China under Grants 51939001, 62371085, 62122069, and 62071431, in part by the Fundamental Research Funds for the Central Universities under Grant 3132023514, and in part by the FDCT-MOST Joint Project under Grant 0066/2019/AMJ.

\renewcommand\refname{\large\textbf{References}}
  
\bibliographystyle{IEEEtrans}   
\bibliography{QShyper}

\begin{strip}
\end{strip}

\newpage

\begin{biography}[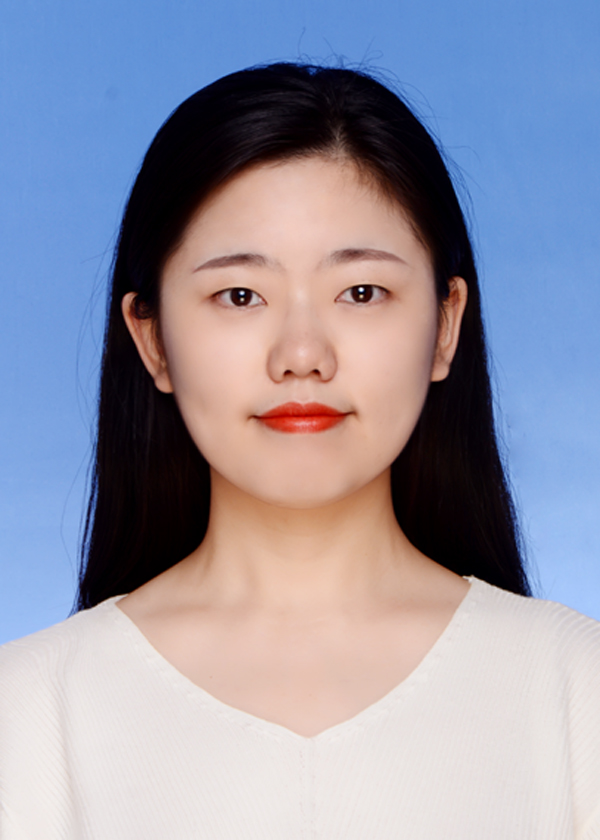]
\noindent
\textbf{Shuang Qi}\ \ received the B.S. and M.S. degrees from Liaoning Normal University, Dalian, China, in 2017 and 2020, respectively. She is currently pursuing the Ph.D. degree with the College of Information Science and Technology, Dalian Maritime University, Dalian, China. Her research interests include maritime communication networks, mobile edge computing, and resource management.
\end{biography}

\begin{biography}[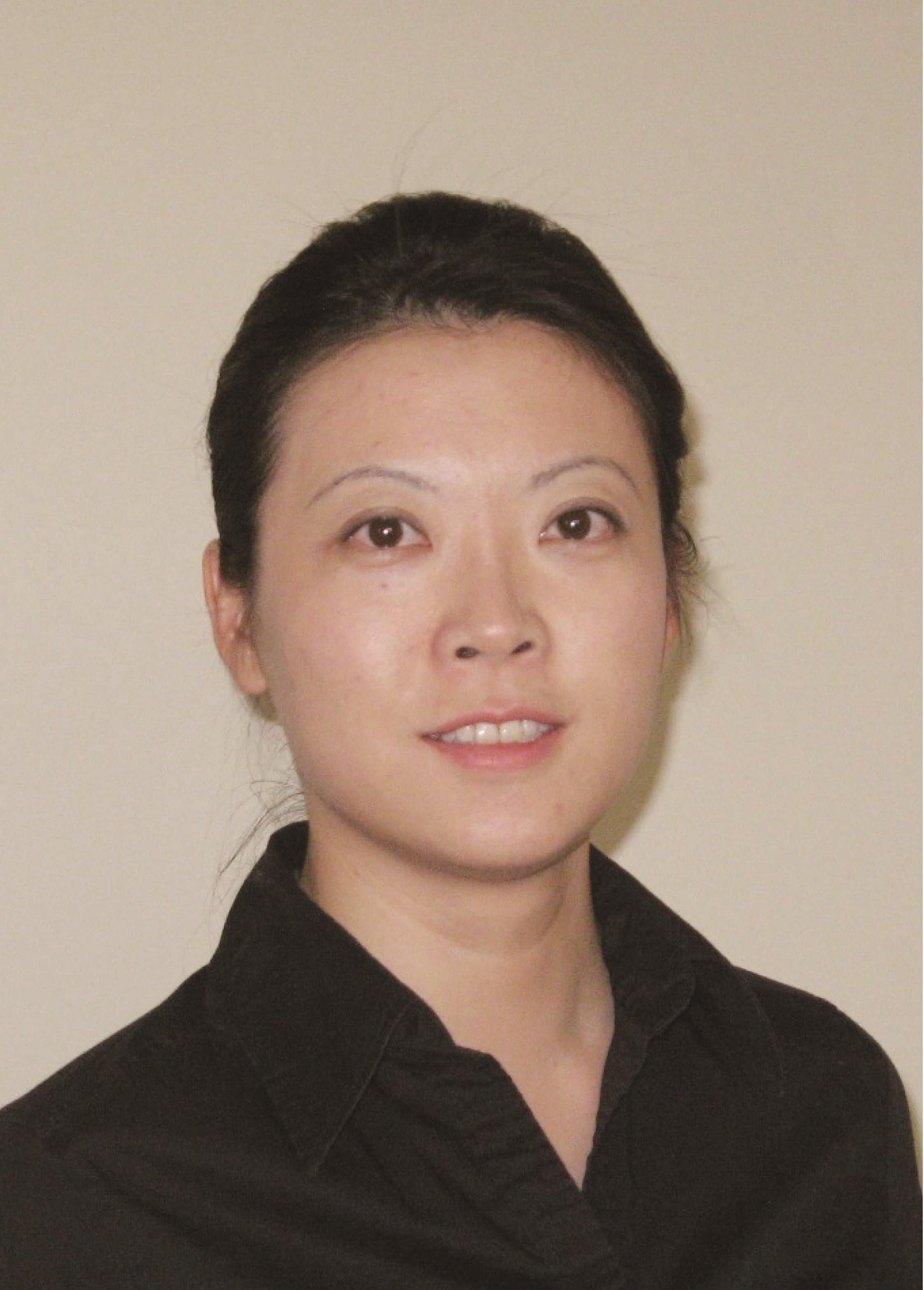]
\noindent
\textbf{Bin Lin}\ \  received the B.S. and M.S. degrees from Dalian Maritime University,
Dalian, China, in 1999 and 2003, respectively and the Ph.D. degree from the Broadband Communications Research Group, Department of Electrical and Computer Engineering, University of
Waterloo, Waterloo, ON, Canada, in 2009. She is currently a Full Professor and the Dean of Communication Engineering with the College of Information Science and Technology, Dalian Maritime University. She has been a Visiting Scholar with George Washington University, Washington, DC, USA, from 2015 to 2016. Her current research interests include wireless communications, network dimensioning and optimization, resource allocation, artificial intelligence, maritime communication networks, and Internet of Things. Prof. Lin is an associate editor of IEEE Transactions on Vehicular Technology and IEEE Internet of Things Journal.
\end{biography}

\begin{biography}[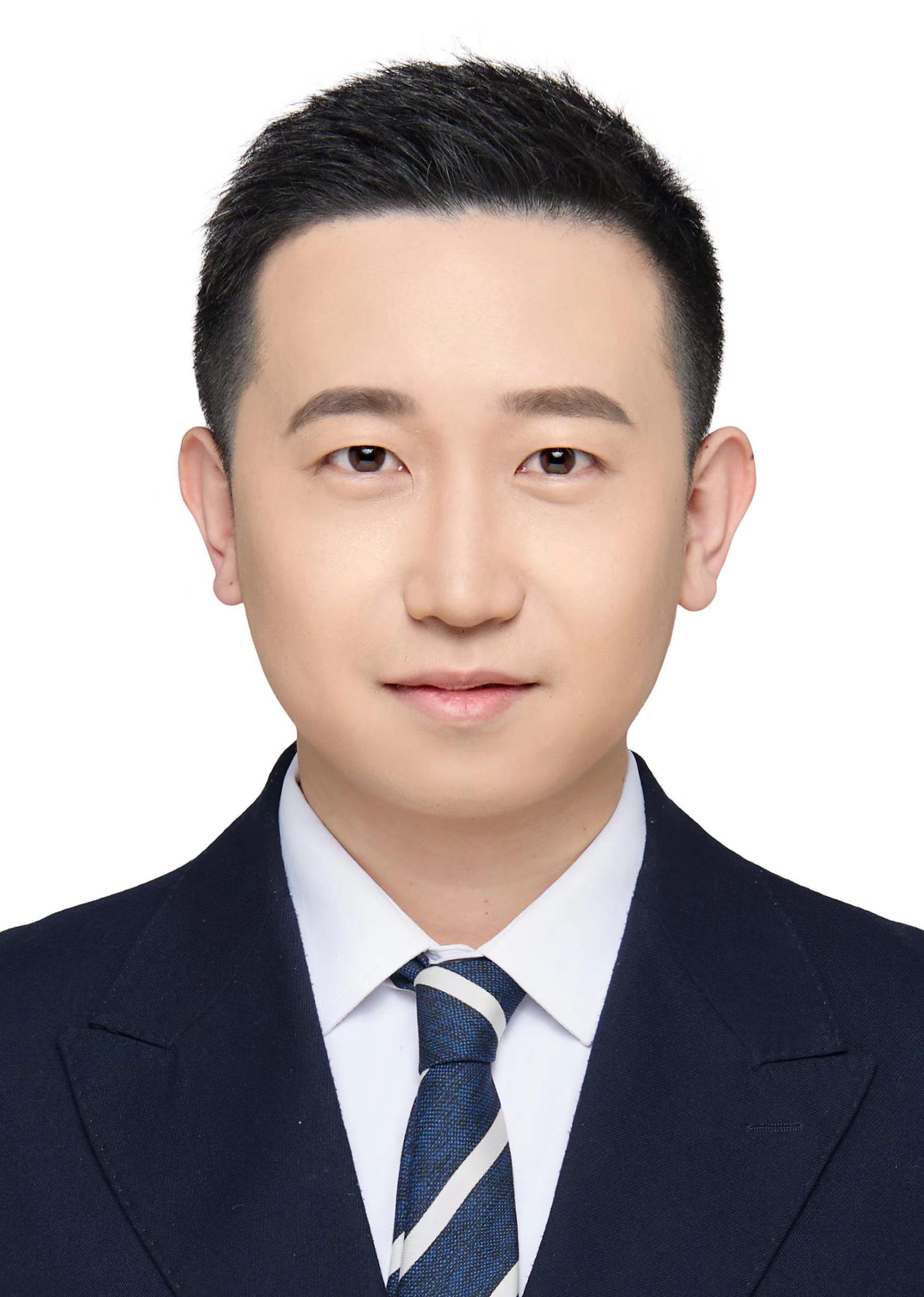]
 \noindent
\textbf{Xu Hu}\ \ received the B.S. degree from Dalian Polytechnic University, Dalian, China, in 2017, and the M.S. degree from Dalian Maritime University, Dalian, in 2020, where he is currently pursuing the Ph.D. degree with the Information Science and Technology College. His research interests include maritime communication networks, space-air-ground-sea integrated communication networks, and stochastic geometry.
\end{biography}

\begin{biography}[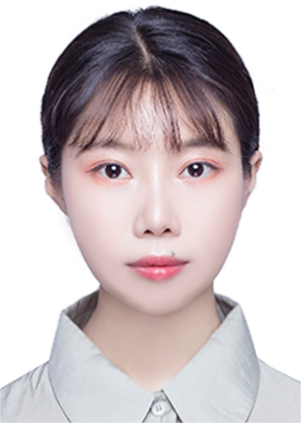]
 \noindent
 \textbf{Chaoyue Zhang}\ \  received the B.S. degree from Wuhan University of Science and Technology, Wuhan, China, in 2017, and the M.S. degree from Dalian Maritime University, Dalian, China, in 2020, where she is currently pursuing the Ph.D. degree with the Information Science and Technology College. Her research interests include maritime communication networks, mobile edge computing, and resource management.
\end{biography}

\begin{biography}[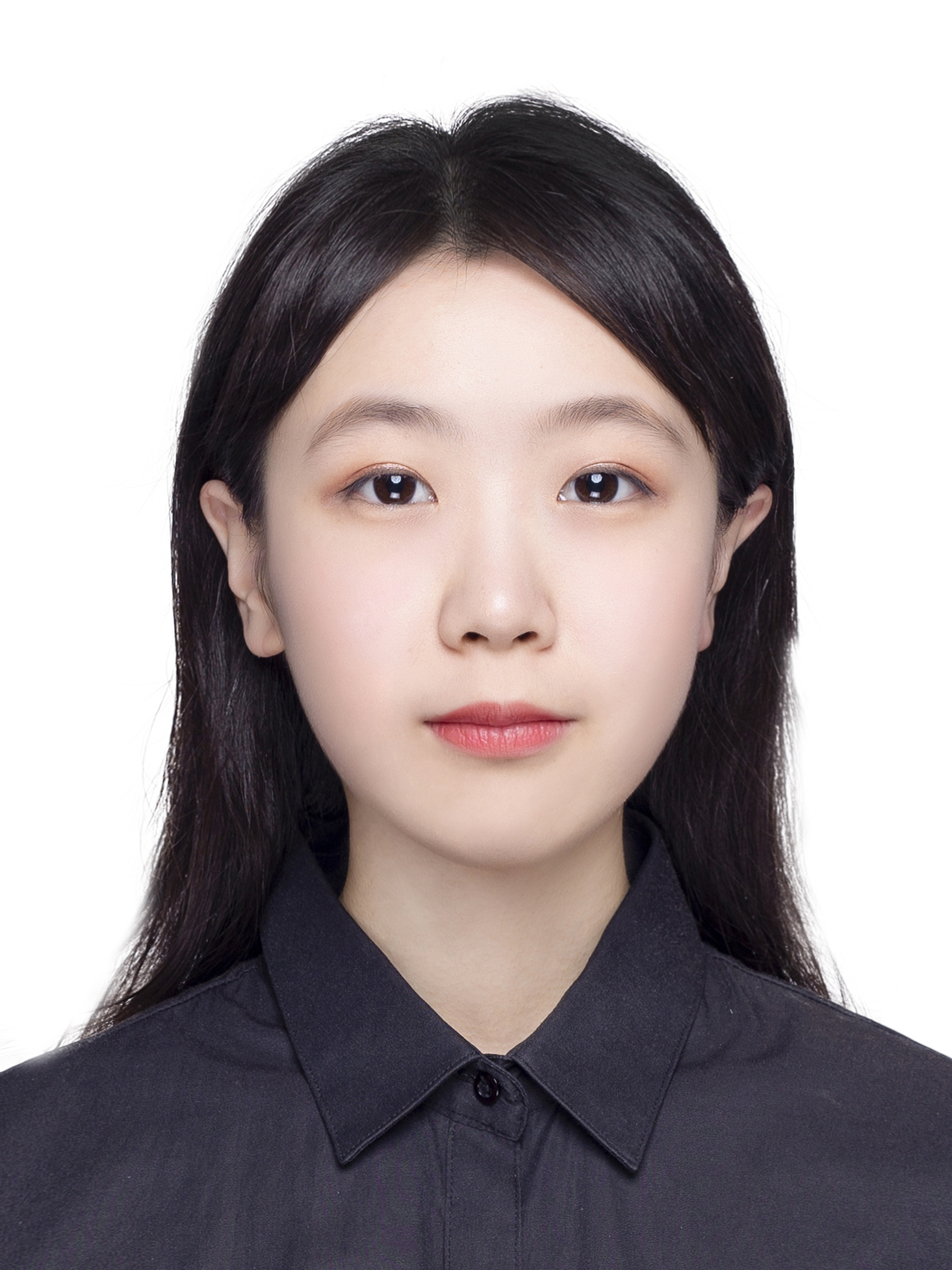]
 \noindent
  \textbf{Luyao Zheng} \ \ received the B.S. degree in School of Information Science and Technology from Dalian Maritime University, Dalian, China, in 2021. She is currently pursuing the Master's degree in Information Science and Technology College at Dalian Maritime University. Her research interests include maritime communication networks and sensor network deployment.
\end{biography}

\begin{biography}[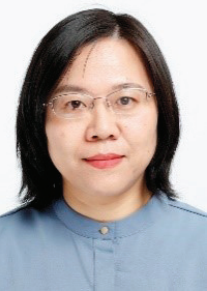]
 \noindent
  \textbf{Liping Qian} \ \ received the PhD degree in Information Engineering from the Chinese University of Hong Kong in 2010. She worked as a postdoctoral research associate at the Chinese University of Hong Kong, China, during 2010-2011. Since 2011, she has been with College of Information Engineering, Zhejiang University of Technology, Hangzhou, China, where she is currently a Full Professor. From 2016 to 2017, she was a visiting scholar with the Broadband Communications Research Group, ECE Department, University of Waterloo. Her research interests include wireless communication and networking, resource management in wireless networks, massive IoTs, mobile edge computing, emerging multiple access techniques, and machine learning oriented towards wireless communications. She was a co-recipient of the IEEE Marconi Prize Paper Award in Wireless Communications in 2011, the Best Paper Award from IEEE ICC 2016, the Best Paper Award from IEEE Communication Society GCCTC 2017, the Best Paper Award from the Digital Communications and Networking in 2021, and the Best Paper Award from IEEE WCNC 2023. She was an Associate Editor of the IET Communications from 2016 to 2022. She is currently on the Editorial Boards of IEEE Transactions on Cognitive Communications and Networking and IEEE Internet of Things Journal.
\end{biography}
\newpage
\begin{biography}[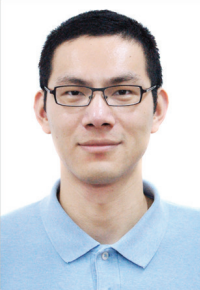]
\noindent
\textbf{Yuan Wu} \ \ is currently an Associate Professor with the State Key Laboratory of Internet of Things for Smart City, University of Macau, Macao, China, and also with the Department of Computer and Information Science, University of Macau. He received the PhD degree in Electronic and Computer Engineering from the Hong Kong University of Science and Technology in
2010. His research interests include resource management for wireless networks, green communications and computing, edge computing and edge intelligence, and energy informatics. He received the Best Paper Award from the IEEE ICC’2016, IEEE TCGCC’2017, IWCMC’2021, and IEEE WCNC’2023. Dr. Wu is currently on the editorial board of IEEE Transactions on Vehicular Technology, IEEE Transactions on Network Science and Engineering, and IEEE Internet of Things Journal.
\end{biography}

\begin{strip}
\end{strip}

\mbox{}
\clearpage
\large
\noindent

  \end{document}